# From Semblions to Language in the Motivated Emotional Mind Model

Wiesław L. Galus and Vladimir Veselov

**Abstract**

We present an extension of the Motivated Emotional Mind (MEM) model describing the development of cognitive and communicative competence in an embodied system. Semblions, hierarchical associative memory structures, link sign forms to sensory content, context, needs and possibilities for action. The programme encompasses meaning acquisition, representational reconstruction, role binding, partner modelling and the transmission of conventions. We distinguish executive and representational closure, together with thresholds for loss of stability, effective readout and entry into a sustained active state. Operator analysis and nonlinear examples specify conditions for transient amplification, bistability and the dependence of results on the metric.

We investigate a computational implementation in a synthetic world through three learning phases, comparisons with associative memory, ablations, Jacobian analysis and parameter sweeps across two independent sets of 30 learning histories. Comprehension accuracy, approximately 80%, depended mainly on the quality of the learned associations. Selecting a request appropriate to the agent's needs achieved 96% accuracy using the learned consequences of communication. Strong recurrence maintained content during a gap but hindered acceptance of a correction. Resetting the state, or temporarily weakening feedback while strengthening the corrective cue, increased correction accuracy from approximately 13% to 77%. Activation without a signal reflected training frequencies, while logit accumulation outperformed recurrence for repeated cues. The tested task provided no evidence that recurrence outperformed associative controls.

These findings support evaluating models through the trade-off between content persistence, responsiveness to correction and the reliability of the evidence guiding action. They define a programme of measurements in humans, animals and embodied robots involving complementary cues, gain regulation and reaction-time calibration. The MEM reproducibility package provides code, seeds, weights, numerical results, tables, figures and automatic comparison with reference outputs, together with a custom-experiment panel. The simulations address simplified communicative functions. Hypotheses concerning consciousness, syntax and transmission between learning partners require separate tests.

## 1 Scope and central claim of the model

Explaining language learning requires specifying stored knowledge, the dynamics of its activation and its relationship to behaviour. We connect these levels through the MEM semblion architecture and operator analysis. The study addresses the acquisition of sign reference and the conditions for reconstruction. A complete natural-language grammar requires further implementation.

In *Semblions of Words*, Galus (2024) proposed that representations of word forms can become associated with extensive memory structures representing objects, actions, properties and more abstract constructions. These structures, termed semblions, connect lower sensory fields with higher cognitive fields. Their organisation supports both the compression of experience and the reconstruction of details from a more general concept. In this account, a word does not carry meaning independently. It provides learned access to part of a world model that can be recognised, recalled, transformed and used in action.

The mathematical MEM model develops this intuition by describing representational matching, competition, associative connections, recurrent reconstruction and the selection of programmes according to an organism's needs (Galus & Starzyk, 2026). The formalism specifies the structure, relevant variables and dependencies, while leaving some functions to be chosen in a particular implementation. Applying it to language requires specifying which representations encode sign form and reference, how their associations arise and how the system recognises the usefulness of its own communication.

The symbol-grounding problem has an extensive history. Harnad (1990) formulated the problem of autonomous symbolic reference. Cell-assembly, perceptual-symbol and retroactivation accounts linked conceptual content to learned sensorimotor configurations (Barsalou, 1999; Damasio, 1989; Pulvermüller, 1999). Tomasello (2003) developed a usage-based account of construction learning. Earlier computational models addressed learning words from visual and auditory input (Roy & Pentland, 2002) and coordinating conventions in language games (Steels, 1995). Cross-situational learning also has direct experimental support (Smith & Yu, 2008). Against this background, MEM proposes a common organisation of prototypes, bodily context, valence, reconstruction and action cost.

The central claim is that language develops as a competence of an embodied MEM system. Sign representations acquire a symbolic function through connections with grounded representations and programmes for their use, while the properties of dynamic operators determine the conditions under which these connections can be activated effectively. The claim encompasses recognition, comprehension, production and the socially corrected use of signs. It requires neither that these abilities emerge simultaneously nor that vocal articulation be their only implementation.

This is a theoretical and methodological study. Its contribution is an explicit integration of these components with a distinction between three thresholds and a procedure for controlling the metric and nonlinear response. Veselov (2026) also addresses the integration of MEM with operator theory. We develop this direction through selected mathematical constructions and tests. The implementation realises selected equations and three learning phases. Biological implications and linguistic composition remain hypotheses.

The Motivated Emotional Mind (MEM) model integrates perception, memory, affect, and action into a single embodied architecture. Its core proposition concerns the interplay of learned sets of representations, known as semblions, the descending reactivation and reprocessing of sensory content, and the linking of this content to interoception and the body's regulatory state.

## 2 Meaning access and experience

Phenomenal consciousness denotes the occurrence of experience with a particular qualitative character. Access consciousness concerns the availability of content for reasoning, planning and behavioural control, following Block's (1995) distinction. Propositional content preserves relations that allow states of affairs to be distinguished and the correctness of a claim to be assessed. Language provides conventional means for expressing such content, and speech is one of its executive modalities. These concepts are related but are not equivalent.

This distinction has direct modelling consequences. An organism can successfully plan a route around an obstacle without naming it. It can also repeat the sound of a word without recognising its referent. An artificial system can transform sentences according to rules without possessing the sensory and regulatory organisation that MEM postulates as the basis of phenomenal experience. No single speech-production test resolves all these issues. We therefore measure execution control, reference recognition, information use and relational generalisation separately.

Here, the meaning of a sign is an organised set of learned connections through which recognising the sign changes predictions, content reconstruction or action selection in a manner appropriate to the situation. The definition encompasses its relationship to an object, possibilities for action, a role within an event and the consequences of using the sign. It extends beyond a single similarity vector. In the initial computational implementation, this operational meaning is sufficient to formulate testable criteria. A complete theory of truth, reference and intentionality lies beyond its scope.

Grounding is historical and causal. A representation of a ball develops through observing different instances, tracking movement, grasping, releasing and recognising the consequences of these actions. The signal “ball” can become associated with part of this organisation. Subsequent word use need not reinstate every earlier sensation. Selective activation of the properties and relations relevant to a task is sufficient. A statement about a ball under a table requires different details from a request to pass the ball.

We also allow concepts to develop after initial contact with language. Nonlinguistic representations provide an anchor, but sign learning can subsequently alter how objects are grouped and relations are noticed. Development proceeds in both directions. Experience gives signs their reference, while signs stabilise and reorganise aspects of experience. This interpretation develops Galus's (2024) proposal without imposing a rigid sequence in which all cognition must precede any language learning.

We propose understanding “shared knowledge” as functional agreement about reference that enables cooperation. Sender and receiver need not possess identical memory structures or identical experiences. They must identify an object, event or intended action with sufficient agreement. The etymology of the Polish term for consciousness may inspire this question, but it does not establish a biological mechanism. The testable hypothesis concerns learning agreement in behaviour and predictions between participants, rather than identifying communication with consciousness by definition.

## 2.1 Definitions of closure and levels of description

A semblion is a consolidated, plastic associative memory structure, described approximately by a prototype, context and valence (Galus, 2015a, 2015b, 2022, 2026; Galus & Starzyk, 2020, 2026). Semblion activation is a transient state of this structure. Reconstruction reinstates part of its content in lower sensory, interoceptive or procedural fields. Reentry, or descending influence, provides the mechanism for this reconstruction. In MEM, secondary perception is the perceptual aspect of reactivating the relevant maps. Its phenomenal interpretation additionally requires the sensory and interoceptive conditions assumed by the model (Galus, 2027). Memory persistence, maintenance of current activation and phenomenal character remain three distinct properties.

Executive closure brings an effector or regulated variable into a target range through feedback. Representational closure denotes a causal return from an active representation, through the reinstatement of expected content at a lower level, to renewed recognition or correction at a higher level. Representational closure need not sustain activity indefinitely. It may involve a single cycle, a finite period of maintenance or entry into the basin of attraction of a stable state. These variants require separate measurements.

We extend the mathematical MEM model with analyses of process dynamics. We distinguish reentry as a route for closing the reconstruction loop, nonnormality as a possible source of transient amplification and nonlinear stabilisation as a condition for bounded maintenance. The mathematical account requires distinguishing threshold crossing from maintaining activation after the threshold has been reached. We supplement this structure with a directional reactivation criterion, basin-of-attraction analysis and a bistable model.

At the activation level, we derive operators from a specified MEM update. In the communication component, we distinguish the internal model of a partner's response from actual signal transmission through the environment. The minimal experiment includes a learning agent and a competent partner using a fixed convention. Intergenerational transmission is treated as a separate extension.

# 3 Variables and the structural core of MEM

We retain the conventions of the mathematical MEM model of Galus and Starzyk (2026). Vector $x(t)$ denotes external input, while $y(t)$ denotes raw interoceptive and proprioceptive signals. Regulated variables form vector $n(t)$, and $b(t)$ integrates bodily, motivational and memory context. Representational activity is $h(t)$. The activity of unit $i$ at level $l$ is denoted by $h_i^{(l)}(t)$. In particular, we avoid using $x$ for the entire state or $s$ for the semblion field, because these uses would conflict with MEM notation.

The basic symbols retain their meanings from mathematical MEM, while the notation for operator analysis extends that formalism. In particular, $x, y, n, b, h, S_m, u_m, a_m, L_{mn}, A, \Pi, J, Q$ receive no new meanings. Indices and distinct typefaces distinguish affect $A(t)$ from streams $A_i^{\cdot,l}$ and graph matrix $\mathcal{A}$, action $a(t)$ from activation share $a_m(t)$, and programme $\Pi$ from policy $\pi$. Appendix B lists the new parameters and their units.

The state used for programme selection is

$$s(t) = \big(h(t), b(t), n(t)\big). \tag{1}$$

The base time is discrete, with step $\Delta t$. Expanding the input streams, we write the representational equation of the MEM core as

$$h_i^{(l)}(t + \Delta t) = f_i^{(l)}\left(A_i^{\mathrm{ff},l} + A_i^{\mathrm{lat},l} + A_i^{\mathrm{fb},l} + A_i^{\mathrm{int},l} + A_i^{\mathrm{ctx},l} + \theta_i^{(l)}\right). \tag{2}$$

All streams on the right-hand side refer to time $t$. Their definitions preserve the direction of influence from the second index to the first.

$$A_i^{\mathrm{ff},l} = \sum_j W_{ij}^{\mathrm{ff},l} h_j^{(l-1)}, \qquad A_i^{\mathrm{lat},l} = \sum_k W_{ik}^{\mathrm{lat},l} h_k^{(l)}. \tag{3}$$

$$\begin{aligned} A_i^{\mathrm{fb},l} &= \sum_j W_{ij}^{\mathrm{fb},l} h_j^{(l+1)}, \\ A_i^{\mathrm{int},l} &= \sum_r W_{ir}^{\mathrm{int},l} y_r, \qquad A_i^{\mathrm{ctx},l} = \sum_q W_{iq}^{\mathrm{ctx},l} b_q. \end{aligned} \tag{4}$$

The level index need not denote a single anatomical layer. It describes a functional position within an organisation that permits lateral and feedback connections. For an increasing activation function, the sign of a weight determines local excitation or inhibition. We retain parameter $\theta_i^{(l)}$ as an additive offset. A biological threshold can be represented in this convention by a negative offset. We distinguish groups of representations with different functions within the same architecture, without adding an independent semantic module.

The linguistic implementation distinguishes pools representing sign forms, objects and properties, actions, relations and social context. Indices $\mathcal{M}_{\mathrm{form}}$ and $\mathcal{M}_{\mathrm{content}}$ denote sets of semblions. Form representations may be auditory, visual or visuomotor. Content representations encompass properties available through more than one modality. This common notation allows speech and signed language to be investigated by changing the input and execution channels.

A semblion retains its original form

$$S_m = \big(\mu_m, \rho_m, v_m\big). \tag{5}$$

Vector $\mu_m$ is a sensory or feature prototype, $\rho_m$ is a remembered context and $v_m$ is valence. This is a reduced description of an extensive organisation. A single prototype need not exhaust the underlying neural structure. Connections between semblions are denoted by $L_{mn}(t)$, where activity in $n$ influences $m$. Together with interlevel connections, they form a structure capable of recognition and reconstruction. An inactive semblion continues to exist as a memory disposition.

Matrices $W^{\mathrm{lat},l}$ describe local interactions between units at a given level, while $L_{mn}$ summarises connections between readouts of memory structures. If both descriptions concern the same physical connections, $L$ should be derived by appropriately projecting the weights to avoid counting its influence twice. The minimal implementation separates local inhibition and within-pool processing from associative connections between pools. Each influence therefore appears only once in the equations.

To describe learning explicitly, we introduce a collective parameter vector $\Omega(t)$ containing all weights, prototypes, contexts and valences. This auxiliary notation for the extension is distinguished from the instantaneous state $s(t)$. We also use temporal traces $e_{mn}(t)$ and consolidation variables to specify plasticity. Separating activity from memory parameters subsequently permits linear approximations of the dynamics without identifying their eigenvectors with stored concepts.

## 4 Competition compression and reconstruction

The basic recognition operation in MEM matches current excitation and context to stored structures or patterns. We retain the matching score

$$u_m(t) = \alpha_s \mathrm{sim}\left(h_{\mathrm{sens}}^{\mathrm{ff}}(t), \mu_m\right) + \beta_b \mathrm{sim}\left(b(t), \rho_m\right) + \xi_v v_m. \tag{6}$$

Coefficients are selected after feature normalisation so that incomparable measurement scales do not arbitrarily determine the result. When a modality is missing, matching is computed only for available components, with their contributions appropriately normalised. An absent visual signal must be distinguished from observing a black object. Distinguishing missing data from their actual values is necessary both for word comprehension and for reconstructing an object outside the field of view.

The MEM core permits winner-take-all (WTA), Top-K selection and soft competition. In the language model, competition operates within functional pools. For pool $g$, we define candidates $\mathcal{C}_g(t)$ and then obtain

$$q_m(t) = \sum_{n \neq m} L_{mn}(t)[u_n(t)]_+, \qquad \tilde{u}_m(t) = u_m(t) + \lambda_L q_m(t). \tag{7}$$

$$a_m(t) = \frac{\exp(\tilde{u}_m(t)/\tau_c)}{\sum_{j \in \mathcal{C}_g(t)} \exp\left(\tilde{u}_j(t)/\tau_c\right)}, \qquad m \in \mathcal{C}_g(t). \tag{8}$$

The activation share is zero outside the candidate set. Candidates are determined from scores before the current normalisation, eliminating algebraic circularity. The associative sum may include candidates from other pools. Parameter $\tau_c$ controls the sharpness of competition, while affect retains its separate definition. A winning form representation can coexist with activation of its referent. Global normalisation leaving only one winner across the entire network would hinder learning their association.

When shares are thresholded, the winners form set $\mathcal{W}_g(t)$. Each pool also includes an insufficient-match category or an independent confidence gate. This is needed because softmax produces a winner even when all candidates have equally poor scores. A high relative share need not indicate reliable recognition. The capacity to express uncertainty is functionally important in language tasks. The system should be able to request clarification instead of assigning a familiar name to an arbitrary object.

Compression retains features relevant to recognition and action while discarding some variation across instances. A “ball” representation does not preserve the full image of every ball encountered. It connects recurring properties with motor dispositions and relations to other objects. Compression need not be reversible. Reconstruction should therefore be understood as context-dependent completion of content rather than retrieval of an identical copy of a past receptor signal.

Recurrent reconstruction in the MEM core takes the form

$$\hat{h}_{\mathrm{sens}}(t) = \sum_{m \in \mathcal{W}(t)} a_m(t)\mu_m, \qquad h_{\mathrm{sens}}^{\mathrm{eff}}(t) = (1 - \lambda)h_{\mathrm{sens}}^{\mathrm{ff}}(t) + \lambda \hat{h}_{\mathrm{sens}}(t). \tag{9}$$

Summation takes place in the relevant modal space, with prototypes from different pools projected onto a common map. Reconstruction weights can be normalised separately for this map so that the number of active pools does not arbitrarily change its amplitude. The value of $\lambda$ lies between zero and one. The reconstructed map influences the next representational transition and is not counted again as an independent observation of the environment.

In the MEM hypothesis, reconstruction of lower fields is associated with secondary perception. Here we primarily investigate its function in recalling an object by name, completing partial information, simulating action consequences and preparing an utterance. These processes require no internal observer viewing a completed image. They are changes within the same system that influence recognition and behaviour. The biophysical conditions sufficient for their phenomenal character remain a separate question.

# 5 Formation of memory structures and persistence of representations

Recognition using ready-made prototypes leaves their origin unexplained. The proposed implementation starts with a small repertoire of units or empty memory slots assigned to recurring configurations. A new unit is created only when existing representations have insufficient absolute matching scores and the signal meets a quality criterion and persists long enough. This prevents allocating a new semblion to every random fluctuation in noise. The novelty threshold is an implementation parameter whose influence must be measured.

For a recognised representation, we assume bounded updates of its prototype and context.

$$\mu_m(t+\Delta t) = \mathrm{Proj}_{\mathcal{D}_\mu}\left[\mu_m(t) + \eta_\mu(t)\chi_m(t)a_m(t)(h_{\mathrm{sens}}^{\mathrm{ff}}(t) - \mu_m(t))\right]. \tag{10}$$

$$\rho_m(t+\Delta t) = \mathrm{Proj}_{\mathcal{D}_\rho}\left[\rho_m(t) + \eta_\rho(t)\chi_m(t)a_m(t)(b(t) - \rho_m(t))\right]. \tag{11}$$

The admissible parameter sets are compact, and gate $\chi_m(t)$ lies between zero and one. It may depend on data quality, temporal correspondence and stable attention, but it does not contain the correct object name supplied by the programmer. For step sizes no greater than one, the update averages the existing pattern and new experience. Projection ensures boundedness even when the implementation uses more general step sizes or additional learning terms.

Features need not update equally quickly. Category properties, features of a particular instance and episodic circumstances belong to different levels of generalisation. Averaging every situation's context into a single vector would impair the distinction between an object and current demand. Components of $\rho_m$ may therefore include broader tolerance ranges or several contextual variants of the same semblion. Object recognition can then persist despite changes in hunger, while action selection may change substantially.

The original MEM rule strengthens $L_{mn}$ through coactivation $a_m a_n$ and weakens the connections through decay. For delayed associations, we introduce an eligibility trace from the standard learning framework (Sutton & Barto, 2018).

$$e_{mn}(t+\Delta t) = \lambda_e e_{mn}(t) + (1-\lambda_e)a_m(t)a_n(t-\delta_{mn}), \qquad 0 \le \lambda_e < 1. \tag{12}$$

Delay $\delta_{mn}$ is a nonnegative multiple of the time step. The update affects the next memory state, preserving causality. Traces in opposite directions may have different delays. This permits modelling both content recall from a sign and sign prediction after recognising an object. Differences in delays alone do not guarantee nonnormality of the full operator, which depends on its complete structure.

The generalised associative rule updates an entire row of connections at once.

$$\mathbf{L}_m(t+\Delta t) = \mathrm{Proj}_{\mathcal{D}_{L,m}}\left[(1-\gamma_L)\mathbf{L}_m(t) + \eta_L(t)(\chi_{mn}(t)e_{mn}(t))_{n\in\mathcal{N}_m}\right]. \tag{13}$$

Vector $\mathbf{L}_m = (L_{mn})_{n\in\mathcal{N}_m}$ comprises connections arriving at representation $m$ from a fixed source set $\mathcal{N}_m$. The projection is Euclidean projection onto the set in Equation (17), enforcing both the individual-weight bound and the sum budget. For $B_m \ge 0$, the set contains zero and is closed and convex, so the projection exists and is unique. In the experiment, the trace reduces to current coactivation, with $\lambda_e = 0$ and $\delta_{mn} = 0$. Weights are frozen after learning.

Persistence should not require uninterrupted excitation. A minimal model can separate fast and consolidated components of a connection whose sum determines effective $L_{mn}$. The slow component is updated through repeated reliable episodes and decays more slowly than the fast component. An implementation may use an exponential moving average of fast weights, activated after repeated confirmation. Two memory timescales are a computational assumption here, rather than an identification with a particular molecular mechanism.

Consolidation is evaluated functionally by a delayed test. After activity is silenced and the learning signal removed, the system should recognise the sign again, reconstruct the appropriate content and perform the task. A persistent attractor alone cannot establish memory for a word. Conversely, correct reactivation after rest can occur when all fast activations decay between episodes. This distinction is fundamental to connecting the MEM architecture with the analysis of recurrent dynamics.

## 5.1 Learning connections between levels

Interlevel connections can be learned by predicting sensory consequences and reconstructing missing data. Rao and Ballard's (1999) model provides a precedent. The following gradient rule specifies an admissible extension. The minimal experiment in Section 16 learns prototypes by clustering and averaging and associations through (13), without learning the complete hierarchy of matrices $W$.

Let $\hat{x}(t + \Delta t)$ and $\hat{y}(t + \Delta t)$ denote decoder outputs based on the current representation and selected action. An example prediction error is

$$
\begin{aligned}
\mathcal{E}(t) &= \mathcal{E}_x(t) + \mathcal{E}_y(t) + \lambda_h \parallel h(t) \parallel_1, \\
\mathcal{E}_x(t) &= \frac{1}{2} \parallel x(t + \Delta t) - \hat{x}(t + \Delta t) \parallel^2, \\
\mathcal{E}_y(t) &= \frac{\lambda_y}{2} \parallel y(t + \Delta t) - \hat{y}(t + \Delta t) \parallel^2.
\end{aligned}
\tag{14}
$$

We update the processing and decoding matrices using

$$
W(t + \Delta t) = \mathrm{Proj}_{\mathcal{D}_W}[W(t) - \eta_W(t) \nabla_W \mathcal{E}(t)]. \tag{15}
$$

Coefficients $\lambda_y$ and $\lambda_h$ are nonnegative. The sparsity term favours limiting the number of simultaneously used units. It does not independently define a semblion. Derivatives follow from composing explicit network functions. The absolute-value-sum norm requires a subgradient. Selection either retains the current candidate set during a step or uses a smooth variant. Updates occur after reading out the next state. That readout must not be treated as information already available to the policy selecting the preceding action.

This engineering rule makes the model concrete without identifying it with an exact biological plasticity algorithm. Replacing it with a local rule would require checking whether the relevant predictions persist. Such a comparison matters because a gradient propagated through many levels assumes information that a local synapse may not receive in the specified form. We therefore distinguish computational realisability from a hypothesis about biological implementation. Both require checking whether prediction also improves in situations different from remembered episodes.

## 5.2 Parameter bounds and activation stability

With bounded activation functions, inputs and projection sets, prototypes, weights and traces remain finite. Trace (12) is a convex average of its previous value and a product of shares between zero and one. If its initial value lies in that interval, every subsequent value does too. Similarly, a prototype update with an appropriate step size remains within the convex hull of admissible observations. These simple properties prevent increases in numerical amplitude from being mistaken for the development of competence.

Boundedness does not establish convergence to a single representation. The system may oscillate, change coalitions and retain several possible responses. With frozen memory, fixed input and a single selection region, a sufficient condition for local contraction of the discrete representational component is

$$
\parallel Df(\mathcal{A}^*) W_{\mathrm{eff}} \parallel_2 < 1. \tag{16}
$$

Here, matrix $W_{\text{eff}}$ includes all currently active pathways depending on the representation under consideration, while $\mathcal{A}^*$ is their total input at the operating point. The condition is sufficient but not necessary. It does not automatically cover body, partner or changing-memory dynamics. The subsystem boundaries must therefore be specified when checking it. Adding feedback requires rederiving the operator and the condition.

Functionally, strong contraction can facilitate rapid suppression of disturbances while shortening the retention of information needed for sequences. Insufficient damping may increase interference between successive words. We therefore seek a parameter range in which the system retains content long enough, correctly separates successive events and can switch tasks, rather than maximising stability alone. This provides another reason to combine spectral conditions with functional analysis.

# 6 How a sign acquires meaning

Consider learning an object name during joint action. The agent observes several objects, follows a partner's gesture and receives an acoustic signal. It simultaneously recognises its own need and the available ways to satisfy it. The sound-form vector and object representation arise in different pools. Their connection strengthens when the relationship recurs across situations and behaviour directed towards the selected object produces a predictable consequence. Co-occurrence is thereby assessed through a history of action.

We introduce no semantic matrix independent of MEM. For $m \in \mathcal{M}_{\text{content}}$ and $n \in \mathcal{M}_{\text{form}}$, we use the same component $L_{mn}$ as for other associations. Variable $q_m$ in Equation (7) therefore becomes a channel for recalling a referent from a recognised sign. In the reverse direction, $L_{nm}$ helps select a form corresponding to the content. A common family of connections expresses continuity between ordinary multimodal associations and word learning.

To increase selectivity, we propose making $\chi_{mn}$ sensitive to three observable circumstances, joint attention, temporal correspondence and prediction error for action consequences. An attention indicator can be computed from gaze direction, gesture, object location or shared movement. Temporal correspondence depends on the interval between a signal and an event. Predictions are assessed by comparing expected environmental changes with observations. None of these signals must identify the correct referent, although together they constrain the space of possible associations.

Accidental correlations remain a problem. If a table is visible whenever “ball” is uttered, a simple Hebbian rule may strengthen both referents. The model therefore needs discriminating situations involving other objects on the same table, the ball elsewhere and different gestures and action consequences. Meaning cannot be uniquely identified from arbitrarily impoverished data. Environmental variability constrains learning, and arbitrary increases in recurrence cannot remove that constraint.

For content representations, $\mathcal{N}_m$ may include the form pool. In the reverse direction, it includes the content pool. In both cases, we require

$$\mathcal{D}_{L,m} = \left\{ \ell \in \mathbb{R}^{|\mathcal{N}_m|} : 0 \leq \ell_n \leq L_{\max}, \quad \sum_{n \in \mathcal{N}_m} \ell_n \leq B_m \right\}. \tag{17}$$

Budget $B_m$ constrains total incoming influence and is enforced after every step of (13). Projection onto interval $[0, L_{\max}]$ alone would be insufficient. The implementation projects each row onto a nonnegative simplex with a bounded sum. For $L_{\max} = B_m = 1$, the additional individual-weight bound is redundant. Learning correct associations still requires discriminating experience.

Meaning is tested through comprehension without the training pattern being present. On hearing “ball”, the system should identify a new instance, distinguish it from a similar object and use it as instructed. On seeing a familiar object, it may reconstruct its name, but successful comprehension need not imply successful production. The form-to-content channel, form-selection procedure and effector control constitute separate dynamic components. This asymmetry is an architectural prediction rather than a necessary consequence of a single gain value.

We represent polysemy as the activation of different coalitions by the same form. Context can increase the matching score of one referent and suppress others. Synonymy corresponds to different forms with partly shared pathways to content representations. A one-to-one dictionary is therefore unnecessary. Different uses may also preserve a common relational schema, supporting the analogy and metaphor discussed by Galus (2024). Relationships between meanings become testable through the transfer of learned expectations, rather than similarity between names alone.

Correction is essential. When a partner responds differently from the agent's prediction, the error need not erase the entire concept. It can update the form association, its context of use or the partner model. Localising change in this way requires distinct memory components. The system can then learn that two social environments use different names for the same object without losing knowledge of its physical properties.

# 7 Regulation affect and communicative action selection

In MEM, motivation originates in regulated variables and their admissible ranges. We retain the one-sided deviations

$$\Delta n_r^-(t) = \max\left(0, n_r^{\min}(t) - n_r(t)\right), \quad \Delta n_r^+(t) = \max\left(0, n_r(t) - n_r^{\max}(t)\right). \tag{18}$$

Vector $d(t)$ contains both groups of deviations. The regulatory cost and original affective signal are

$$C(t) = \sum_{r=1}^{R} \left[\alpha_r(\Delta n_r^-(t))^2 + \beta_r(\Delta n_r^+(t))^2\right], \qquad A(t) = g\left(d(t)\right). \tag{19}$$

Nonnegative weights set cost units and the asymmetry of consequences when bounds are exceeded. Tolerance limits can depend on time of day, activity or developmental stage, but must be explicit in a local analysis. Receptor signal $y(t)$ observes a bodily state, while $n(t)$ is its regulated variable. They need not be identical. A sensor has its own noise, delay and scale, and regulatory representation may require integrating several readings.

Scalar $A$ compresses a multidimensional situation and should not replace the entire interoceptive pattern. Two states with similar pressure intensity may require opposite actions, such as warming or cooling. Information about the type of need remains in $d$, $b$ and the structure of active semblions. In the MEM hypothesis, coupling to interoception gives states organism-centred significance. In the computational implementation, this currently constitutes a precisely specified regulatory function.

The sign of affect requires additional care. If $g$ depends only on current violations, it cannot distinguish two histories ending at the same $d$ when one represents improvement and the other deterioration. When change must be evaluated, we allow an explicit extension of $g$ incorporating the cost difference and context. A positive evaluation of success does not follow from a nonnegative deviation alone. Distinguishing need pressure from outcome valence prevents harmful events from being reinforced merely because they produce strong excitation.

The original modulation of learning rate in proportion to affect intensity is a useful approximation within a limited range. The proposed implementation uses a bounded function.

$$\eta_L(t) = \eta_{L0}\, m_A\left(|A(t)|, b(t)\right), \qquad 0 \le m_A \le m_{\max}. \tag{20}$$

The function may increase, saturate or decline under overload. Its shape is an experimental hypothesis. MEM does not imply that stronger affect must always increase operator nonnormality or accelerate learning. We update valences $v_m$ using a signal with an explicitly defined positive or negative meaning and a bounded range, preserving the original dependence of change on the activation of the relevant semblion.

Actions are selected at the level of programmes $\Pi$, or sequences of operators $T_j$. We retain the MEM evaluation

$$J\left(\Pi \mid s(t)\right) = \mathbb{E}\left[\sum_{k=0}^{T} \gamma^k C(t + k\Delta t; \Pi) \mid s(t)\right], \qquad Q\left(\Pi \mid s(t)\right) = -J\left(\Pi \mid s(t)\right). \tag{21}$$

Execution cost can be added explicitly, for example as effort or action duration. A communicative act is one procedure for influencing the environment. If the agent cannot obtain water independently, a programme for attracting a partner and using a sign may have a lower expected regulatory cost. Knowledge of a name need not vary directly with thirst, while its usefulness in current programme selection does.

A procedural gap occurs when no known programme attains the required value.

$$K(t) = \mathbf{1}\left\{\max_{\Pi \in \mathcal{P}(t)} Q\left(\Pi \mid s(t)\right) < \theta_Q\right\}. \tag{22}$$

Threshold $\theta_Q$ concerns the adequacy of the predicted action. It is distinct from the amplitude of an arbitrary neural mode. An agent may recognise an object and its name perfectly yet lack a way to obtain help. Exploring new gestures and utterances then expands its procedural repertoire. Consolidation depends on improved predicted and observed effectiveness, beyond activation intensity alone.

## 7.1 Affect as a modulator of access and the closure threshold

In the two-regime proposal, affect influences both learning and the current availability of content. To preserve MEM notation, we use $A(t)$ for affect, $a_m(t)$ for a semblion's activation share and $a(t)$ for elementary action. Coefficient $\kappa$ retains its role in modulating plasticity in the source model. Dynamic saturation coefficients receive separate symbols.

One possible explicit implementation of modulation is

$$\lambda(t) = \sigma\left(c_\lambda + d_\lambda |A(t)| + \mathbf{w}_\lambda^\top b(t)\right), \qquad \sigma(z) = (1 + e^{-z})^{-1}. \tag{23}$$

$$k_{\mathrm{rp}}(t) = k_0 \exp\{d_k |A(t)|\}, \qquad \Theta_m^{\mathrm{rp}}(t) = \Theta_{m,0}^{\mathrm{rp}} \exp\{-d_\Theta |A(t)|\}. \tag{24}$$

Coefficient $\lambda(t)$ determines the relative contribution of reconstruction to MEM sensory fusion, while dimensionless $k_{\mathrm{rp}}(t) > 0$ scales selected descending connections. These quantities differ because a mixing share is distinct from total loop gain. Constants $c_\lambda, d_\lambda, d_k, d_\Theta$ and vector $\mathbf{w}_\lambda$ are fitted to data, while $k_0 > 0$ and $\Theta_{m,0}^{\mathrm{rp}} > 0$ are reference values. Threshold $\Theta_m^{\mathrm{rp}}$ applies to the measured reactivation channel. It does not replace the MEM winner-share threshold $\Theta$ or decision threshold $\theta_Q$. Variable $z$ in the logistic-function definition is solely its scalar argument.

The signs of modulation parameters are modelling hypotheses. Positive $d_k, d_\Theta$ describe a variant in which stronger pressure facilitates closure. This does not imply a monotonic increase in nonnormality or recognition accuracy. High excitation may produce false reactivations and reduced selectivity. Experiments should separate sensory threshold, decision criterion, learning rate and reconstruction share. Sign-dependent effects of affect require separately defined functions of positive and negative valence in place of an absolute value.

# 8 Three loops and two regimes of closure

The first loop connects an effector command to its sensory consequences. During vocalisation it includes vocal-tract movement, proprioception and hearing. During gesturing it includes hand movement, proprioception and vision. Its function is to learn which signal a command actually produces and how to correct execution. Speech-control models such as Guenther's (2016) provide a relevant reference. Correct execution alone leaves the signal's reference to an object or social goal undetermined.

The second loop operates within representational organisation. Higher structures activate lower fields and associations, enabling recall of a sound, imagery of a gesture or prediction of an utterance without executing it. In the equations, this involves connections $W^{\mathrm{fb}}$, $L$ and reconstruction (9). Disabling the effector need not eliminate access to word form. Conversely, a functioning motor-sensory loop does not by itself ensure reconstruction of rich content from a name.

The third loop includes the partner and shared environment. The sender produces a signal, the receiver changes attention or behaviour, and both participants perceive the consequences. We introduce agent indices $A$ and $B$ and environmental state $\zeta(t)$ to describe this loop. A signal sent by one participant becomes part of the other's receptor input after an actual delay. The receiver is given neither the sender's semblion index directly nor the correct interpretation of its intention.

The joint dynamics have the schematic form

$$
\begin{aligned}
\zeta(t+\Delta t) &= F_{\text{env}}\big(\zeta(t), a^A(t), a^B(t)\big), \\
x^A(t) &= R^A\big(\zeta(t)\big), \qquad x^B(t) = R^B\big(\zeta(t)\big).
\end{aligned}
\tag{25}
$$

Here, $a^A$ and $a^B$ denote elementary actions at the MEM programme level, distinct from activation shares $a_m$. Transmission delays can be incorporated into the environmental state as a signal queue. Each participant's regulated variables additionally undergo the physical consequences of receiving an object, assistance or information. Communicative success therefore has observable consequences rather than an externally assigned “I was understood” label.

The partner model is a learned prediction of responses to a signal in a given context. Initially, it may concern only movement direction or approach time. Later, it may incorporate what the partner attended to and which objects it could previously see. Such memory should not immediately be interpreted as a complete theory of mind. Its function is evaluated by whether the agent selects messages more accurately when the receiver's knowledge and capabilities change.

Social feedback can be compared with playback of recorded responses. If sensory streams are similar but a partner's response depends on the current signal in only one condition, a learning difference indicates the role of communicative agency. Goldstein and Schwade's (2008) findings on caregiver responses contingent on vocalisation motivate this experimental control. They do not establish a particular resolvent operator, but constrain accounts of learning based exclusively on passive sound exposure.

Each loop therefore has a distinct learning target, the effects of the agent's own movement, the possibilities for internal reconstruction and the effects of the partner's behaviour. They interact through the same semblions and programmes but can be separated experimentally. This allows predictions of selective impairments, including execution difficulties with preserved comprehension, accurate repetition without reference use, and sign comprehension with limited initiation of communication.

## 8.1 Two regimes of closure within three loops

The three loops describe pathways of influence, while the two regimes identify the level at which a closure criterion is met. A motor-sensory loop may function mainly in the executive regime. It can also participate in representational closure if learned structures recognise the expected and received signals. Internal reconstruction allows closure without overt movement, and the social loop adds the actual consequences of communication. The three-loop description is therefore consistent with the distinction between two regimes.

In the executive regime, a signal activates a programme whose consequences are corrected until the goal is reached. Stability depends on controller dynamics, delays and execution constraints. A physical movement stop ensures, at most, bounded position and does not establish controller convergence. Automated syllable repetition can use this regime without recalling its referent. This specifies the function of the circuit under analysis, while memory and learning may remain active elsewhere in the organism.

In the representational regime, recognised content determines reconstruction, and reconstruction influences renewed matching and competition. Confirmation concerns content agreement beyond signal amplitude alone. If the expected image mismatches the data, the loop may change the winning coalition or initiate a supplementary action. Internal reconstruction of a word's sound and recognition of its referent may use different, partly overlapping circuits.

Reentry is necessary for the descending reconstruction loop defined here. Consolidated weights can nevertheless support pattern recognition in a feedforward architecture. We therefore test the additional usefulness of reconstruction through ablation and associative controls, rather than assuming its necessity for every task.

## 8.2 Five components of meaning acquisition

We distinguish five components of the mechanism of meaning. They are a recognisable sign form, a representation of its referent, a learned connection between them, a programme for using the sign and a representation of the consequences for the partner and the agent's own situation. In MEM these correspond, respectively, to form pools, content pools, connections $L_{mn}$, programmes $\Pi$ and a model of the social consequences of action.

The form level can develop through statistical learning and control of the agent's own effector. The reference level draws on earlier and concurrently developing semblions of objects, actions and relations. Linking form with content requires discriminating experience. A communicative programme requires consequences the agent can learn and predict. The partner model allows the programme to be adjusted to the partner's attention and past experience. None of these components can be replaced by the maximum resolvent norm.

This account explains how accurate signal imitation can coexist with poor comprehension, and comprehension with execution difficulties. It does not assign one damaged block to every clinical case. Echolalia, naming disorders and communicative failures have diverse mechanisms. The model's testable unit is a functional profile and its response to intervention, beyond a symptom label alone.

# 9 Representing relations syntax and novel combinations

## 9.1 Why a set of recognised words is insufficient

Moving from names to utterances requires preserving how contents are connected. Representations of “a dog bites a person” and “a person bites a dog” must differ despite containing the same object and action names. A sum of word prototypes is commutative and cannot preserve this difference by itself. Similarity to a remembered utterance may assist recognition of a familiar sentence but does not ensure systematic use of novel combinations. A linguistic account of access therefore requires relational structure that assigns representations to particular positions within an event.

Following Galus (2024), this can be understood as a dynamic semblion, an organised memory of a process in which objects participate in actions with temporally ordered consequences. It need not constitute a module detached from perception. Recognising who initiated movement, what moved after contact and where an action ended is already useful for nonlinguistic action. Linking these distinctions to linguistic conventions subsequently allows similar events to be described and elicited. Feldman and Narayanan's (2004) embodied account of meaning also provides inspiration.

## 9.2 Minimal binding of roles and fillers

We propose an explicit, mathematically simple specification related to tensor-product representations (Smolensky, 1990). This does not identify a unique biological code for syntax. Let $\mathbf{e}_j$ be a fixed basis of relational slots, and $h_{\mathrm{role},j}(t)$ the activation of content assigned to slot $j$. We represent an event as part of the MEM activation vector.

$$h_{\mathrm{evt}}(t) = \sum_{j=1}^{J_r} \mathbf{e}_j \otimes h_{\mathrm{role},j}(t). \tag{26}$$

In a minimal task, slots may correspond to the initiator, action, affected object and context. With an orthonormal basis, content can be read out unambiguously.

$$h_{\mathrm{role},j}(t) = \left(\mathbf{e}_j^{\top} \otimes I\right) h_{\mathrm{evt}}(t). \tag{27}$$

Exchanging the fillers of the initiator and object slots changes $h_{\mathrm{evt}}$ unless the fillers are identical. This gives a formal condition for distinguishing roles without creating a separate code for every possible sentence. Event prototype $\mu_m$ can include this ordered vector, whose recognition still uses the MEM similarity function. Connections $L$ link the pattern with the names of participants, actions and corresponding utterance constructions.

If one role filler has dimension $d_h$, representation (26) has dimension $J_r d_h$ and grows linearly with the number of slots. Orthonormal roles provide a predefined format, but assigning observed content to a slot requires separate learning. We do not implement this assignment here. Section 16 reports results for names of individual objects.

Acquiring a construction links positions or markers in a sign sequence to relational slots. In a language with relatively fixed word order, sequence position may strongly predict a role. In an inflected language, endings and agreement matter. The model should not receive one word-order rule as a universal definition of relations. It may instead possess sequence memory, an attention mechanism and the ability to learn predictions. Which form features become reliable role cues depends on experience within a particular communicative environment.

## 9.3 Sequence memory and programme composition

We represent temporal order using an auxiliary trace $z(t)$ that forms part of $h(t)$, rather than naming the entire state.

$$z(t + \Delta t) = \lambda_z z(t) + U_z h_{\mathrm{form}}(t), \qquad 0 \leq \lambda_z < 1. \tag{28}$$

For a finite vocabulary $\mathcal{V}$ and a fixed length limit $L_{\mathrm{seq}}$, we consider only a finite language $\mathcal{L}_{\mathrm{test}} \subseteq \bigcup_{j=1}^{L_{\mathrm{seq}}} \mathcal{V}^j$ belonging to the class of regular languages. The role representation specifies meaning within this restricted task. It does not establish recognition of arbitrary context-free languages or unbounded embedding. Those claims would require an explicit memory mechanism and a separate test.

MEM operator $T_j$ maps a state and action to the next state. A schema such as “move the object into the container” can therefore be represented as a programme with object and destination slots. Utterance production corresponds to a programme that successively selects forms associated with the fillers. Comprehension runs in the reverse direction, from recognised forms and relational cues to event reconstruction and action prediction. Knowledge of action and its linguistic description need not be symmetric, although they may use shared memory components.

The principal test involves combinations excluded from training. An agent familiar with “dog”, “person” and “pushes” should distinguish both directions of action for a previously unseen pair. Instances, positions, perspective and signal channel should vary to rule out memorisation of a surface sequence. Transfer provides stronger evidence for relational structure than reproducing arbitrarily long sequences of familiar utterances. It concerns the tested relations and need not imply command of complete natural-language syntax.

We apply an analogous criterion to metaphor. Transferring a container schema from physical space to task organisation is functionally justified when it preserves specified relations, such as boundaries, containment and crossing. Bringing word vectors closer alone does not demonstrate this ability. The model should predict which schema consequences transfer to the new domain and which are rejected as inappropriate. The general proposal of searching for similarities is thereby restricted to testable behaviour over relational structures.

# 10 Explicit dynamics of the whole system

## 10.1 Causal closure and executive functions

An architectural description becomes a dynamic model only after every updated quantity has been specified. State $s(t)$ suffices as an argument of the original MEM policy, but analysing learning and joint action additionally requires parameter memory, traces and the environment. We therefore define the extended state

$$\Xi(t) = \left(s^A(t), s^B(t), \Omega^A(t), \Omega^B(t), e^A(t), e^B(t), \zeta(t)\right). \tag{29}$$

The vector also contains sequence and reconstruction traces in the appropriate components of $h$. When delays are used, the necessary buffers are included. This matters because calling current activations a state does not automatically make a delayed system Markovian. In the minimal implementation, all history needed for the next update must be available in $\Xi$. Random influences are described by a separate input $\xi(t)$ with an explicit distribution.

For a concrete implementation, we assume logistic or hyperbolic activation functions, Gaussian similarity after feature standardisation, linearly saturating context integration and parameter projections onto bounded sets. Vector $b$ can be updated as

$$b(t + \Delta t) = (1 - \alpha_b)b(t) + \alpha_b \tanh\left(B_y y(t) + B_n n(t) + B_h h(t)\right), \quad 0 < \alpha_b \leq 1. \tag{30}$$

Matrices $B_y$, $B_n$ and $B_h$ have dimensions compatible with the corresponding spaces. In an initial experiment they may be fixed sparse maps or parameters learned by predicting subsequent readings. They do not contain object names. The regulated state changes according to task physics, including resource consumption, energy input, assistance received and action costs. For example, a single resource decreases continuously and increases after the appropriate object is successfully obtained. The same function applies to all compared architectures.

We predict operator consequences using an explicit transition model with finitely many parameters. One option is a single-hidden-layer network with $\tanh$ nonlinearity, receiving $s(t)$ and an action code and predicting changes in $h$, $b$ and $n$. Weights are updated by minimising squared prediction error, with a norm-bounding projection. The model receives the actual next state as an action consequence, without a symbolic interpretation of a sentence. An object's change in position is available through receptors, whereas a correct semantic label need not be.

We also retain the original definitions of perceptual error and exploration, $r(t) = \| h_{\mathrm{sens}}^{\mathrm{ff}}(t) - \hat{h}_{\mathrm{sens}}(t) \|_2^2$, $I(t) = \varphi(r(t), |A(t)|) \in [0,1]$ and $\varepsilon(t) = \varepsilon_{\min} + (\varepsilon_{\max} - \varepsilon_{\min})I(t)$, where $0 \leq \varepsilon_{\min} \leq \varepsilon_{\max} \leq 1$. Function $\varphi$ combines mismatch with regulatory pressure, and $\varepsilon(t)$ is the probability of programme exploration. To preserve the meaning of $r(t)$ in mathematical MEM, local amplitude in the nonlinear examples is subsequently denoted by $r_{\mathrm{amp}}$.

Programme values are computed by rolling this model forward over a fixed horizon and summing costs according to Equation (21). With a finite repertoire, selection can be $\varepsilon$-greedy. The highest-$Q$ programme is selected with probability $1 - \varepsilon(t)$, otherwise a random candidate is selected. Exploration probability depends on the MEM curiosity function combining reconstruction error with regulatory pressure. The expected value of this procedure remains well-defined when the system lacks complete knowledge of the world's state.

## 10.2 Order of operations within a step

A step begins by reading receptors from the environmental and bodily state. Representational streams, matching scores and activation coefficients are then computed from existing memory. Current reconstruction becomes part of the short-term memory used in the next step. The policy selects or continues a programme, which generates an elementary action. The environment and resources change accordingly. Observed consequences then update predictions and the relevant memory parameters. The choice of an action cannot use the future consequence that the action will produce.

We express the complete process as a single mapping

$$\Xi(t + \Delta t) = \mathcal{F}_{\Delta t}\big(\Xi(t), \xi(t)\big). \tag{31}$$

Mapping $\mathcal{F}_{\Delta t}$ composes explicit updates instead of replacing them with an unspecified competence function. The implementation in Section 16 includes prototypes, associations, reconstruction and learning communicative consequences. Other components, including an extensive world model and hierarchy learning, specify further extensions.

### 10.3 Boundary between activity and learning

When investigating a single linguistic response, $\Omega$ can be temporarily frozen. Activation, body and environment then evolve with fixed memory. When investigating vocabulary development, parameters must change. An operator computed with frozen weights cannot establish stability of the entire learning process. Weight changes may shift the operating point, alter the number of candidates and create new feedback connections. Operator properties therefore require monitoring throughout training.

The “full state” also depends on the research question. Brief name recall can be analysed using activity in a few pools under fixed context. Communication requires adding the partner and transmission. Autonomous resource maintenance requires variables $n$. A reduction is admissible if it specifies what is fixed and which influences are omitted. Results for a reduced articulatory circuit cannot be interpreted as results for the entire cognitive system.

## 11 From MEM equations to local dynamic operators

### 11.1 Local linearisation of the discrete system

With fixed memory, we restrict the state to dynamic variables $\Xi_d$ while parameters $\Omega$ remain externally fixed. Derivatives are computed at $\delta\Omega = 0$. Frozen coordinates are excluded rather than added as apparent neutral directions. For a specified input, we choose operating point $\Xi_d^*$. If the mapping is differentiable nearby, a small deviation satisfies

$$\begin{aligned} \delta\Xi_d(t + \Delta t) &= G\,\delta\Xi_d(t) + B\,\delta u(t) + O\big(\|\delta\Xi_d\|^2\big), \\ G &= D_{\Xi_d}\mathcal{F}_{\Delta t,d}(\Xi_d^*). \end{aligned} \tag{32}$$

Input $\delta u$ denotes a controlled experimental forcing, such as a brief sign-form signal. It is distinct from the original matching score $u_m$. For asymptotic stability of the linear discrete system, all eigenvalues of $G$ must lie inside the unit circle. The resolvent has complex-plane argument $z$, and frequency response is evaluated on the unit circle. Negative real parts of eigenvalues provide the criterion for a continuous-time generator, rather than directly for $G$.

Top-K rules, projections and thresholding are piecewise smooth. We compute the operator within a fixed-gate region or differentiate smooth selection. Section 16 compares the analytical derivative of the same map with central differences. The weight matrix is not identified with the Jacobian without accounting for nonlinearities.

### 11.2 Continuous time as an explicit extension

To analyse frequency response through a resolvent with argument $i\omega$, we introduce a separate relaxation model with representational equations

$$\begin{aligned} \tau_l \dot{h}^{(l)} &= -h^{(l)} + f^{(l)}\big(A^{tot,l}\big), \\ A^{tot,l} &= A^{\mathrm{ff},l} + A^{\mathrm{lat},l} + A^{\mathrm{fb},l} + A^{\mathrm{int},l} + A^{\mathrm{ctx},l} + \theta^{(l)}. \end{aligned} \tag{33}$$

Constants $\tau_l$ specify relaxation times. For the full continuous system we write $\dot{\Xi}_d = F(\Xi_d; \Omega)$, including suitable body and environment equations. This proposed dynamic implementation preserves MEM streams but is not automatically identical to the original discrete update. For small steps, Euler's method gives $G \approx I + \Delta t H$, where $H = D_{\Xi_d}F$. This relationship requires a compatible numerical scheme and sufficiently small step, and cannot be assumed for an arbitrary previously specified discrete operator.

For the representational component, the corresponding derivative block is

$$H_{ij}^{(l,k)} = \tau_l^{-1}\left[-\delta_{lk}\delta_{ij} + f_i^{(l)\prime}\left(A_i^{tot,l,*}\right)W_{ij}^{(l,k)}\right]. \tag{34}$$

Quantity $A_i^{tot,l,*}$ denotes the total argument of the nonlinearity, the sum of streams and the offset in Equation (2) at the operating point. It is not an additional affective variable. Interaction blocks through context and body follow from the chain rule. If $A = g(d(n))$, its dynamic influence is not an independent external input. Derivatives must also include the change in $A$ caused by a change in $n$.

Operator indices have a causal interpretation. Entry $H_{mn}$ describes the influence of component $n$ on the rate of change of component $m$. In an auditory-motor system, the command-to-hearing block is therefore in the auditory row and motor column. Reversing this convention would misinterpret the channels. The full operator encompasses nonlinear derivatives, relaxation, receptor transformations and bodily feedback in addition to the connection matrix.

## 11.3 Resolvent analysis of a specified channel

For a stable continuous approximation and selected output $o = C\delta\Xi_d$, we define

$$\mathcal{R}(z; H) = (zI - H)^{-1}, \qquad \mathcal{G}_{\mathrm{out,in}}(i\omega) = C(i\omega I - H)^{-1}B. \tag{35}$$

Matrix $B$ determines stimulus location, while $C$ selects the measured response. Separate channels can be investigated from form to content, content to form, higher representations to a lower map, and sender signal to receiver response. Full-resolvent amplification differs from selected-channel amplification. A large response in a task-irrelevant direction need not improve comprehension. Singular values of the channel matrix identify the most responsive input-output combinations, which must then be related to behaviour.

For two linearly coupled subsystems, direct and feedback influences can also be separated. Eliminating one block yields a Schur complement containing the pathway through the other subsystem. This specifies precisely how feedback connections change the response. The resolvent summarises all such pathways in a local approximation. It constitutes neither an additional biological connection nor a synonym for reentry. In this derived sense, operator analysis supplements the structural MEM model.

## 11.4 Block structure of executive and representational operators

We distinguish three subvectors of $h$, modal-map activity $h_{\mathrm{sens}}$, executive activity $h_{\mathrm{exec}}$ and activity in higher fields participating in semblion readout $h_{\mathrm{assoc}}$. The last is neither a separate memory substance nor a matrix of stored prototypes. Their small deviations are denoted by $v_s, v_e, v_c$ and combined into $v$. Context and regulation are temporarily fixed. If they vary during the response, their deviations must be included in the operator.

$$v = (v_s^\top, v_e^\top, v_c^\top)^\top, \qquad \dot{v} = H_{\mathrm{rec}}v + B_{\mathrm{in}}d_{\mathrm{in}}(t). \tag{36}$$

$$H_{\mathrm{rec}} = \begin{pmatrix} H_{ss} & H_{se} & H_{sc} \\ H_{es} & H_{ee} & H_{ec} \\ H_{cs} & H_{ce} & H_{cc} \end{pmatrix}, \qquad H_{\mathrm{ref}} = \begin{pmatrix} H_{ss} & H_{se} \\ H_{es} & H_{ee} \end{pmatrix}. \tag{37}$$

Block $H_{ij}$ is the derivative of the rate of change in group $i$ with respect to group $j$ activity, evaluated at the same operating point. Its dimension is $N_i \times N_j$, where $N_i$ is the number of coordinates in the relevant group. Matrix $B_{\mathrm{in}}$ introduces external perturbation $d_{\mathrm{in}}$. This notation distinguishes the perturbation from regulatory violation vector $d(t)$. Block $H_{sc}$ contains the descending reconstruction pathway, $H_{cs}$ the recognition-return pathway, and blocks indexed by $e$ the corresponding executive influences.

Operator $H_{\mathrm{ref}}$ reduces the system to the executive circuit with associative-group influence disabled. Simply deleting its rows and columns is insufficient if that group still influences the circuit under analysis. Explicit elimination, as described in Appendix A, is then required. A representational operator can also exist without an active effector through coupling between groups $s$ and $c$.

To separate pathways, we also write

$$H(k_{\mathrm{rp}},\lambda) = H_{\mathrm{base}}(\lambda) + k_{\mathrm{rp}}K_{\mathrm{rp}}(\lambda), \qquad K_{\mathrm{rp}}(0) = 0. \tag{38}$$

Matrix $H_{\mathrm{base}}$ contains the fixed dynamic component, and $K_{\mathrm{rp}}$ the specified blocks of enabled reconstruction. Dependence on $\lambda$ must follow from the actual fusion rule, without multiplying an already included influence again. If other $W^{\mathrm{fb}}$ connections still reconstruct lower maps, setting only $\lambda$ to zero does not fully ablate reentry. A valid intervention covers every pathway implementing the reconstruction under investigation.

Setting the block diagonal of $H_{\mathrm{rec}}$ to zero yields intergroup interactions alone, but not a universal reentry operator. Executive and ascending pathways remain included. Its commutator may provide a useful auxiliary characteristic, while amplification and stability are computed for the full damped operator. Assigning an effect exclusively to the descending pathway requires comparing the system with and without that pathway.

## 11.5 Directional amplification instead of a product of norms

For a two-level loop, we introduce open responses $R_{ss}(z) = (zI - H_{ss})^{-1}$ and $R_{cc}(z) = (zI - H_{cc})^{-1}$. One traversal from the associative level through the sensory level and back has matrix

$$\mathcal{L}_{\mathrm{rp}}(z) = R_{cc}(z)H_{cs}R_{ss}(z)H_{sc}. \tag{39}$$

Argument $z$ is a complex Laplace frequency, and $I$ is an identity matrix of the relevant block dimension. Each resolvent has units of time and each $H$ block has inverse-time units, so $\mathcal{L}_{\mathrm{rp}}$ is dimensionless. The closed response contains factor $\left(I - \mathcal{L}_{\mathrm{rp}}\right)^{-1}$ whenever the inverse exists. An eigenvalue of $\mathcal{L}_{\mathrm{rp}}(z)$ reaching one indicates a possible pole, subject to block poles and possible cancellations.

This formulation develops the original intuition about reentry gain while preserving multiplication order and signal direction. Multiplying the norms of two blocks and the full resolvent provides, at most, a bound that generally loses directional alignment information. It is not an equivalent closure condition and may have incorrect dimensions if units are unspecified. For linguistic data we select form input and content output. For internal reconstruction tests we select associative input and sensory output.

# 12 Nonnormality and transient amplification

## 12.1 Mathematical properties and their interpretation

An operator is normal if it commutes with its Hermitian adjoint. We therefore retain the appropriate condition

$$HH^{\dagger} = H^{\dagger}H, \qquad \nu(H) = \frac{\| HH^{\dagger} - H^{\dagger}H \|_F}{\| H \|_F^2 + \varepsilon_0}. \tag{40}$$

We call $\nu$ the normalised commutator measure, distinguishing it from Henrici's classical departure from normality. Constant $\varepsilon_0$ is a small regulariser with units matching the squared operator norm. A real nonsymmetric matrix can be normal, as illustrated by a damped-rotation generator. Unequal directional couplings are therefore insufficient to establish nonnormality. The measure also depends on coordinate scaling, so state units and norm must be fixed before comparing models.

For a continuous operator whose spectrum lies in the left half-plane, we define maximum transient amplification as

$$G_{\max} = \sup_{t \geq 0} \| e^{Ht} \|_2, \qquad \omega(H) = \lambda_{\max}\left(\frac{H + H^{\dagger}}{2}\right). \tag{41}$$

Nonnormal amplification and its role in memory and selective activity have previously been developed in neural models (Ganguli et al., 2008; Goldman, 2009; Hennequin et al., 2012, 2014; Murphy & Miller, 2009). Subcritical transitions involving nonnormal dynamics and nonlinearity have classical precedents in flow theory (Baggett & Trefethen, 1997; Trefethen et al., 1993). Our examples control thresholds in a MEM task and do not establish these mechanisms as novel.

A positive numerical abscissa $\omega(H)$ indicates a direction in which the norm initially increases. Asymptotic stability therefore allows short-lived growth. Nonnormality alone nevertheless guarantees neither large amplification in a fixed norm nor usefulness for a task. The excitation direction may differ from the most responsive direction. For language, we therefore ask whether a form signal activates the appropriate content rapidly and selectively enough, beyond the existence of an arbitrary amplified direction.

We define the pseudospectrum as the points at which the resolvent norm exceeds the inverse admissible perturbation magnitude, together with the spectrum itself.

$$\Lambda_{\varepsilon}(H) = \sigma(H) \cup \{z \notin \sigma(H) : \| (zI - H)^{-1} \|_2 > \varepsilon^{-1}\}. \tag{42}$$

Interpretation requires specifying the perturbation class. The standard pseudospectrum admits arbitrary matrices of a given norm, whereas biological change may affect only selected connections. Structured perturbations preserving modality divisions or weight signs may therefore be more appropriate. Trefethen and Embree (2005) provide the mathematical framework, while biologically admissible changes remain part of the MEM model and experimental design.

## 12.2 An example of amplification without meaning acquisition

Consider two activity components in dimensionless time, with nonnegative coupling parameter $k_{\mathrm{tr}}$.

$$H_{\mathrm{tr}} = \begin{pmatrix} -1 & k_{\mathrm{tr}} \\ 0 & -1 \end{pmatrix}, \qquad e^{H_{\mathrm{tr}} t} = e^{-t} \begin{pmatrix} 1 & k_{\mathrm{tr}} t \\ 0 & 1 \end{pmatrix}. \tag{43}$$

Both eigenvalues equal minus one, so the system is asymptotically stable. Exciting the second component can nevertheless transiently amplify the first. The exact propagator norm is

$$\| e^{H_{\mathrm{tr}} t} \|_2 = \frac{e^{-t}}{2} \left( \sqrt{k_{\mathrm{tr}}^2 t^2 + 4} + k_{\mathrm{tr}} t \right). \tag{44}$$

For $k_{\mathrm{tr}} > 2$, the maximum occurs at $t_* = \sqrt{1 - 4/k_{\mathrm{tr}}^2}$ and exceeds one. For weaker coupling, the norm does not exceed its initial value. The polynomial factor arises from a Jordan block and is not universal for every nonnormal operator. The components can be related to form and content only after their learning history has been specified. An amplifier alone does not explain word reference, relations or communicative consequences.

## 12.3 An example of stabilisation with a normal operator

A normal system with bidirectional coupling can sustain a nonlinear state after losing linear stability. Such a circuit need not be exclusively executive. Its variables can also represent the higher-to-lower reconstruction pathway. For positive damping parameter $\gamma_{\mathrm{d}}$ and coupling $k_{\mathrm{sym}}$, we have

$$H_{\mathrm{sym}} = \begin{pmatrix} -\gamma_{\mathrm{d}} & k_{\mathrm{sym}} \\ k_{\mathrm{sym}} & -\gamma_{\mathrm{d}} \end{pmatrix}, \qquad \zeta_{\pm} = -\gamma_{\mathrm{d}} \pm k_{\mathrm{sym}}. \tag{45}$$

Adding saturation $-\kappa_{\mathrm{sat}} \| v \|_2^2 v$ yields the following equation for amplitude $r_{\mathrm{amp}}$ along the dominant normalised eigenvector.

$$\dot{r_{\mathrm{amp}}} = (k_{\mathrm{sym}} - \gamma_{\mathrm{d}}) r_{\mathrm{amp}} - \kappa_{\mathrm{sat}} {r_{\mathrm{amp}}}^3, \qquad r_{\mathrm{amp},\pm} = \pm \sqrt{\frac{k_{\mathrm{sym}} - \gamma_{\mathrm{d}}}{\kappa_{\mathrm{sat}}}}, \quad k_{\mathrm{sym}} > \gamma_{\mathrm{d}}. \tag{46}$$

The nonzero state's stability exponents are $-2(k_{\mathrm{sym}} - \gamma_{\mathrm{d}})$ and $-2k_{\mathrm{sym}}$, both negative. Quantities $\zeta_{\pm}$ are eigenvalues, $\gamma_{\mathrm{d}}$ is damping and $\kappa_{\mathrm{sat}}$ is the saturation coefficient. They do not replace MEM discount $\gamma$, fusion $\lambda$ or learning modulation $\kappa$. This is supercritical stabilisation. Its existence does not demonstrate language acquisition, but shows that stabilisation itself does not require nonnormality.

Biologically, the two coordinates may provisionally represent activity deviations in cooperating lower sensory and higher associative populations. Damping $\gamma_{\mathrm{d}}$ corresponds to decay, coupling $k_{\mathrm{sym}}$ to mutual excitation and the term containing $\kappa_{\mathrm{sat}}$ limits growth. Above $k_{\mathrm{sym}} = \gamma_{\mathrm{d}}$, the zero state loses stability and activity can persist. A possible functional counterpart is maintaining an image, a word sound or working-memory content. More biologically detailed models relate integration and maintenance to recurrent excitation, inhibition and slow NMDA dynamics (Wong & Wang, 2006). This does not identify our variables with particular brain regions.

The example concerns activation of an existing representation, leaving its meaning acquisition and conscious experience outside the test. Because the resting state becomes unstable, selective stimulus-driven recall has not yet been obtained. The signs of branches $r_{\mathrm{amp},+}$ and $r_{\mathrm{amp},-}$ follow from the symmetry of deviations about baseline and denote neither valence nor negative firing rates. “Normal” and “nonnormal” have algebraic meanings without clinical connotations.

Comparisons between normal and nonnormal systems control spectrum, coordinate scale, input-output channels and nonlinearity. Ordinary matrix symmetrisation usually changes the spectrum and coupling strength. Even preserving the spectrum does not control every connection cost. Each comparison should therefore specify the properties held fixed and address the same functional task.

## 12.4 Reactivation criterion and two closure thresholds

Let $v_0$ be the deviation after a brief stimulus, and $c_m^{\top}$ a normalised readout of the activation pattern of the investigated semblion. Within the linear region, its response is $c_m^{\top} e^{Ht} v_0$. The readout direction is fixed using independent recognition trials, rather than selected after finding the greatest amplitude. For a finite window $T_{\mathrm{rp}}$, we define

$$\mathcal{A}_m(H, v_0) = \max_{0 \le t \le T_{\mathrm{rp}}} \mathrm{Re}(c_m^{\top} e^{Ht} v_0), \qquad \mathcal{A}_m(H, v_0) \ge \Theta_m^{\mathrm{rp}}. \tag{47}$$

Real matrices and vectors suffice for the basic implementation. Taking the real part is necessary only in complex notation. The threshold has the same units as the readout. For an actual temporally extended stimulus, the single initial condition must be replaced by the convolution

$$o_m(t) = c_m^{\top} e^{Ht} v_0 + \int_0^t c_m^{\top} \, e^{H(t-\tau)} B_{\mathrm{in}} d_{\mathrm{in}}(\tau) \, d\tau. \tag{48}$$

Variable $o_m$ is the measured output, and $\tau$ is the integration-time variable. The threshold criterion is operational and additionally requires correct pattern identification, selectivity against competitors and a behavioural response. In a language task, amplitude cannot replace a reference criterion.

The norm definition provides only the bound

$$\mathcal{A}_m(H, v_0) \le \| c_m \|_2 \; G_{\max}(H) \; \| v_0 \|_2. \tag{49}$$

If the right-hand side is below threshold, reactivation cannot occur within this approximation. If it exceeds threshold, reactivation is possible but is not guaranteed for a particular $v_0$ and readout. This avoids inferring a claim about every stimulus from a maximum over all directions. A stable normal operator does not amplify the norm of a free response beyond its initial value, but can respond to an already suprathreshold stimulus, continuous forcing or a change in the nonlinear basin of attraction.

For the operator family in the previous section, we define the spectral abscissa and first linear threshold.

$$\alpha_{\mathrm{sp}}(H) = \max_{\zeta \in \sigma(H)} \mathrm{Re}\zeta, \qquad k_{\mathrm{lin}} = \inf\{k \geq 0 : \alpha_{\mathrm{sp}}\big(H(k, \lambda)\big) \geq 0\}. \tag{50}$$

Symbol $\sigma(H)$ denotes the spectrum, and $\zeta$ one of its elements. We assume that the family starts in the stable region. If the set is empty, the threshold is infinite. Stability below the first threshold does not imply instability at every larger $k$. If restabilisation occurs, the relevant interval must be specified.

We define the reactivation threshold for a fixed task as

$$k_{\mathrm{eff},m} = \inf\{k \geq 0 : \mathcal{A}_m(H(k, \lambda), v_0) \geq \Theta_m^{\mathrm{rp}}\}. \tag{51}$$

Subcritical reactivation is possible when $k_{\mathrm{eff},m} < k_{\mathrm{lin}}$ and the baseline state remains linearly stable. The definition depends on stimulus amplitude and direction, observation window and channel. It operationalises a threshold for a particular task rather than providing a universal constant for a species or language.

## 12.5 Why saturation is insufficient and how to obtain a persistent state

For a Hurwitz operator $H$, consider a radial cubic damping term. Its amplitude structure is motivated by the classical Hopf normal form (Kuznetsov, 2006). Applying it to a general MEM operator remains a phenomenological assumption and does not establish a Hopf bifurcation.

$$\dot{v} = Hv - \kappa_{\mathrm{sat}} \parallel v \parallel_2^2 v, \qquad \kappa_{\mathrm{sat}} > 0. \tag{52}$$

In the autonomous case, its exact solution is

$$v(t) = \frac{e^{Ht} v_0}{\sqrt{1 + 2\kappa_{\mathrm{sat}} \int_0^t \parallel e^{H\tau} v_0 \parallel_2^2 \, d\tau}}. \tag{53}$$

This can be checked by differentiation. The denominator is at least one, and the numerator tends to zero for a Hurwitz operator, whose spectrum lies in the open left half-plane. Every trajectory therefore tends to zero. Saturation limits transient growth but does not convert it into an autonomously sustained nonzero subcritical state in this model. Maintenance by continuous input remains possible and must be explicitly described as a forced state, with input included in the equation.

As an independent control model of bistability, we consider positive radial feedback at intermediate amplitudes and inhibition at large amplitudes.

$$\dot{v} = H\big(k_{\mathrm{rp}}\big)v + \beta_3 \parallel v \parallel_2^2 v - \kappa_5 \parallel v \parallel_2^4 v, \qquad \beta_3 > 0, \; \kappa_5 > 0. \tag{54}$$

Coefficients $\beta_3$ and $\kappa_5$ describe the positive cubic term and quintic saturation, respectively. Equation (54) is not derived from the general MEM functions $f_i^{(l)}$. For example, expanding $\tanh(Wh)$ produces powers of components $Wh$ rather than the isotropic term $\parallel h \parallel^2 h$. Results (54)–(57) therefore concern the control model. Section 12.7 separately tests an elementwise MEM update directly.

A mathematical reference for this nonoscillatory bistability is the subcritical pitchfork bifurcation with a stabilising quintic term (Strogatz, 2015, Section 3.4). An analogous amplitude structure occurs in the Bautin bifurcation (Guckenheimer & Kuznetsov, 2007), which concerns oscillations and does not identify our example as a Bautin bifurcation. Wilson and Cowan's (1972) excitatory-inhibitory population models provide biological context for saturating responses, multistability and hysteresis. They do not derive the exact vector term $-\kappa_{\mathrm{sat}} \parallel v \parallel_2^2 v$. The polynomials used here phenomenologically approximate bounded population responses and are not established neurophysiological laws.

Suppose $H$ has a real normalised eigenvector $e_+$ with eigenvalue $-a_k < 0$. On the invariant line $v = r_{\mathrm{amp}} e_+$, we obtain

$$\dot{r_{\mathrm{amp}}} = -a_k r_{\mathrm{amp}} + \beta_3 {r_{\mathrm{amp}}}^3 - \kappa_5 {r_{\mathrm{amp}}}^5, \qquad r_{\mathrm{amp},\pm}^2 = \frac{\beta_3 \pm \sqrt{\beta_3^2 - 4\kappa_5 a_k}}{2\kappa_5}. \tag{55}$$

Variable $r_{\mathrm{amp}} \geq 0$ is amplitude on the positive half-line. For $0 < a_k < \beta_3^2/(4\kappa_5)$, a stable zero state, unstable threshold $r_{\mathrm{amp},-}$ and radially stable amplitude $r_{\mathrm{amp},+}$ coexist. The vector model additionally requires checking transverse stability. The derivative of the radial equation's right-hand side is positive at $r_{\mathrm{amp},-}$ and negative at $r_{\mathrm{amp},+}$. This gives an exact mechanism of bistability and hysteresis. Entry into and extinction of an active state may occur at different parameter values.

Persistent closure requires the trajectory to enter the appropriate attractor's basin.

$$\exists t_* \leq T_{\mathrm{rp}}:\ v(t_*) \in \mathcal{B}(\mathcal{A}_m^{\mathrm{att}}), \qquad \mathrm{dist}(v(t), \mathcal{A}_m^{\mathrm{att}}) \to 0. \tag{56}$$

Symbol $\mathcal{A}_m^{\mathrm{att}}$ denotes the attractor of the investigated pattern, $\mathcal{B}$ its basin and dist distance in a fixed metric. Away from the dominant line, the basin boundary is not a sphere of radius $r_{\mathrm{amp},-}$. Below, we determine its intersection with the stimulus direction by bisection, rather than equating a norm crossing with entry into the attractor.

## 12.6 Nonlinear threshold and control of metric dependence

We first compare two operators with identical spectra in fixed dimensionless coordinates using the Euclidean norm. Both receive the same isotropic nonlinearity (54).

$$H_{\mathrm{nn}} = \begin{pmatrix} -1 & 6 \\ 0.1 & -1 \end{pmatrix}, \qquad H_{\mathrm{n}} = \begin{pmatrix} -1 & \sqrt{0.6} \\ \sqrt{0.6} & -1 \end{pmatrix}. \tag{57}$$

Both operators have eigenvalues $-1 \pm \sqrt{0{,}6}$. For $\beta_3 = \kappa_5 = 1$, amplitudes on the dominant line are $r_{\mathrm{amp},-} = 0{,}585804$ and $r_{\mathrm{amp},+} = 0{,}810452$. The threshold comparison depends on the physical metric. The linear matrices satisfy exactly $H_{\mathrm{n}} = P H_{\mathrm{nn}} P^{-1}$, where $P = \mathrm{diag}(1/\sqrt{60}, 1)$. Coordinate change $\tilde{v} = Pv$ therefore also requires transforming the nonlinearity.

$$\dot{\tilde{v}} = H_{\mathrm{n}} \tilde{v} + \beta_3 \left(\tilde{v}^\top M \tilde{v}\right) \tilde{v} - \kappa_5 \left(\tilde{v}^\top M \tilde{v}\right)^2 \tilde{v}, \qquad M = P^{-\top} P^{-1} = \mathrm{diag}(60{,}1). \tag{58}$$

In this representation, $\| \tilde{v} \|_M^2 = \tilde{v}^\top M \tilde{v} = \| v \|_2^2$. Numerical trajectories satisfy $\tilde{v}(t) = Pv(t)$ with maximum error $1{,}1 \cdot 10^{-10}$ over interval $[0{,}80]$. For $v_0 = (0{,}0{,}2)^\top$, both descriptions of the same system reach physical amplitude $0{,}810452$. Using ordinary $\tilde{v}^\top \tilde{v}$ in place of $\tilde{v}^\top M \tilde{v}$ creates a different nonlinear model. The original comparison is therefore admissible for two circuits under one fixed metric and isotropic saturation, but does not establish a coordinate-independent advantage.

For unit direction $q$, we define the nonlinear threshold

$$\theta_{\mathcal{B}}(H, q) = \inf\{a > 0 : \mathrm{dist}(v(t; aq), \mathcal{A}_+^{\mathrm{att}}) \to 0\}, \qquad \| q \|^2 = 1. \tag{59}$$

Here, $a$ is cue amplitude, $v(t; aq)$ the solution of the full Equation (54), and $\mathcal{A}_+^{\mathrm{att}}$ the positive active state. Amplitude bisection, DOP853 integration to $t = 220$ and relative and absolute tolerances $2 \cdot 10^{-11}$ and $2 \cdot 10^{-13}$ yield Table 1. Directional minimisation is restricted to the positive quadrant. In the normal system, the dominant eigenvector attains the minimum.

**Table 1.** Thresholds for entry into the positive attractor of the radial model in a fixed Euclidean metric.

| Excitation criterion | $H_{\mathrm{nn}}$ | $H_{\mathrm{n}}$ |
|---|---|---|
| Direction $q = (0{,}1)^\top$ | 0.174090 | 0.815419 |
| Excitation criterion | $H_{\mathrm{nn}}$ | $H_{\mathrm{n}}$ |
| Minimum in the positive quadrant | 0.171832 | 0.585804 |

The minimising direction for $H_{\mathrm{nn}}$ is approximately $(0{,}161457{,}0{,}986880)^\top$. Amplitudes $0{,}174090 \pm 10^{-7}$ in direction $(0{,}1)^\top$ produce decay and an active state, respectively. The result persists when integration is extended to $t = 440$. Bisection determines where the cue direction intersects the basin boundary. The normal-to-nonnormal threshold ratio is approximately 4.7 for the fixed direction and approximately 3.4 when comparing directional minima.

The linear response to $(0{,}0{,}2)^\top$ reaches a norm of only $0{,}507823$ at approximately $1{,}30384$, below $r_{\mathrm{amp},-}$. Reaching the attractor depends on the interaction of directional dynamics and the positive cubic term already during response growth. Linear amplification alone does not explain switching. Quantity $G_{\max} = 2{,}57453$ is a separate maximum over all directions.

Negative radial exponent $2r_{\mathrm{amp},+}^2\left(\beta_3 - 2\kappa_5 r_{\mathrm{amp},+}^2\right)$ and transverse exponent $-2\sqrt{0{,}6}$ confirm stability of the final state. The result concerns the specified nonlinear model and metric. It does not isolate nonnormality from nonlinearity orientation, weight costs or physical population scaling.

A functional interpretation is selective recall of existing content from a partial cue. Biological implementation nevertheless requires specifying an activity scale and saturation mechanism. Fixed weights mean that meaning acquisition is not tested here. The next section examines whether a similar effect occurs with an elementwise update permitted by MEM.

## 12.7 A test in an elementwise discrete MEM model

We select two representational degrees of freedom, zero offsets and no input after the cue. Equation (2) specialises to

$$h_{k+1} = f(Wh_k), \qquad f_i(z_i) = \tanh(z_i + z_i^3), \qquad W = I + 0{,}1H. \tag{60}$$

Index $k$ numbers updates, $h_k \in [-1{,}1]^2$, and function $f$ acts separately on each coordinate. Its shape is an implementation hypothesis rather than a fit to measurements. Its expansion is

$$f(Wh) = Wh + \frac{2}{3}(Wh)^{\odot 3} - \frac{13}{15}(Wh)^{\odot 5} + O(\| h \|^7), \qquad G(h) = \mathrm{diag}\left(f_i'((Wh)_i)\right)W. \tag{61}$$

Power $\odot j$ denotes elementwise exponentiation, and $f_i'(z) = (1 + 3z^2)\left[1 - \tanh^2(z + z^3)\right]$. A positive cubic and negative quintic term arise with an elementwise structure different from (54). Computations use the full bounded function rather than the truncated polynomial.

For both matrices in (57), the spectral radius of $G(0) = W$ is $0{,}977460 < 1$. After 4000 updates from $h_0 = (0{,}0{,}1)^\top$, the nonnormal system reaches $(0{,}918547{,}0{,}097923)^\top$ with final-Jacobian spectral radius $0{,}923772$, while the normal system returns to zero. Thresholds in direction $(0{,}1)^\top$ are $0{,}077789$ and $0{,}346302$, respectively. With a stronger cue, the normal system also has a stable active state at approximately $(0{,}930455{,}0{,}930455)^\top$. For cue $h_0 = (0; 0{,}6)^\top$, the nonnormal system reaches a second stable active state $(0{,}999494; 0{,}833351)^\top$, where $\rho(G) = 0{,}751507$. The same cue takes the normal system to the symmetric state above, where $\rho(G) = 0{,}456866$. This test links switching to the MEM update but still concerns a selected fixed-weight circuit and a physically fixed metric. Operator learning is tested separately in Section 16.

# 13 Multimodal integration and measuring dynamics

## 13.1 Operator measurement and the problem of proxies

When estimating from data, signal asymmetry cannot be equated with generator nonnormality. A properly defined cross-spectral matrix is Hermitian, $S(\omega) = S(\omega)^\dagger$. Its anti-Hermitian component therefore does not measure nonnormality of hidden dynamics. Numerical differences may reflect estimation error. Nor does a resolvent maximum automatically locate a phonological or semantic category. A channel must be linked to an independent content readout and validated intervention predictions.

A more appropriate approach identifies a state-space model, controls variable scales and validates its intervention predictions. The operator can be estimated from responses to known stimuli or from a time series under explicit observation and noise assumptions. The identified model is then tested against new perturbations. The commutator, resolvent and transient amplification are computed only for an operator validated in this way. EEG or MEG data additionally require controlling source mixing, which terminology such as effective connectivity or directional correlation alone does not resolve.

## 13.2 Multimodal closure and response nonadditivity

Consider two modalities with operators $H_1, H_2$ and coupling blocks $C_{12}, C_{21}$.

$$H_{\text{multi}} = \begin{pmatrix} H_1 & C_{12} \\ C_{21} & H_2 \end{pmatrix}. \qquad (62)$$

The first block index denotes the receiving modality, and the second the sending modality. Blocks $C_{ij}$ derive from the relevant MEM connections, including $L_{mn}$ and their implementation in the active network. They are not a second copy of the same connections. With coupling disabled, the block-diagonal operator $H_1 \oplus H_2$ provides the reference comparison.

Nonnormality of the coupled operator is not the sum of its component measures. Two scalar groups with operators $H_1 = H_2 = -1$ have zero commutator. Unidirectional coupling $C_{12} = k_{\text{tr}}$, $C_{21} = 0$ produces the nonnormal matrix in the earlier example. This does not guarantee loop closure, since that example has no return pathway between groups. Still less does it establish meaning grounding. Closure requires identifying the relevant circuit and the contribution of reconstruction.

Functional nonadditivity can be measured from responses to two stimuli $d_1, d_2$ in the same context.

$$\Delta_{12}(t) = o(t; d_1, d_2) - o(t; d_1, 0) - o(t; 0, d_2) + o(t; 0, 0). \qquad (63)$$

Variable $o(t)$ is a predetermined readout of activity in a specified population, sensory reconstruction or behaviour. Under identical linear dynamics, $\Delta_{12} = 0$ even for a nonnormal operator. A nonzero contrast may arise from nonlinearity or changing context. We therefore compare the full model, connection ablation and an additive control with the same input information. Attribution to reentry requires dependence on an active descending pathway.

The multimodal hypothesis predicts that a learned congruent combination of an object's name and feature may lower the appropriate coalition's reactivation threshold more than a shuffled combination. The effect should depend on learning history and connection direction. Strengthening an incongruent association may impair performance. No general principle establishes that arbitrary asymmetry improves integration or that adding modalities always helps.

# 14 Development of competence and separation of timescales

## 14.1 Ontogeny as overlapping processes

Language development involves effector control, learning signal regularities, concept formation, reference recognition, intentional sign use and relational organisation. Each ability is graded and measured with a different task. The first clear production of a word is observable but need not mark the onset of its comprehension. A single global order parameter obscures differences between competences and complicates interpretation of apparent jumps. MEM instead allows distinct channels and their associated memory changes to be tracked.

Saffran et al. (1996) showed that eight-month-old infants use statistical regularities in a brief speech stream. This constrains phonological models. Transition information must be able to influence segmentation before fluent utterance production. In the proposed implementation, sequence traces and learning recurring fragments serve this role. A recognised fragment need not already have object meaning. That aspect requires linkage with nonlinguistic experience and a separate task.

Bergelson and Swingley (2012) reported evidence of comprehension of some frequent nouns in infants aged six to nine months. This supports separating comprehension from articulatory competence in the model. Observation and joint attention can contribute to form-to-content learning, while production additionally requires motor control. We neither predict one age for every child nor infer an already adult-like noun concept from this experiment.

Manual babbling in children exposed to signed language indicates that important developmental regularities extend beyond the vocal channel (Petitto & Marentette, 1991). In our model, changing the effector and associated sensory map should preserve the association-learning mechanism. Such a computational experiment would be particularly informative. A model necessarily requiring a vocal-auditory loop would not cover these cases. Modal differences still affect temporal precision, signal visibility and execution control.

## 14.2 Local thresholds and predicted dissociations

A marked or steep increase in accuracy may accompany crossing a local selection threshold as weights are learned gradually. A discrete choice in one trial must nevertheless be distinguished from accuracy across trials. For two competitors, Equation (8) gives the continuous relationship $a_1 = \{1 + \exp[-(\tilde{u}_1 - \tilde{u}_2)/\tau_c]\}^{-1}$. Quantities $\tilde{u}_1, \tilde{u}_2$ are post-priming matching scores, $\tau_c > 0$ controls competition sharpness, and $a_1$ is an activation share rather than the probability of a correct response. Only the additional rule $a_1 > \Theta$, with $0 < \Theta < 1$, introduces threshold gating. Noise and attentional variability usually smooth aggregate transitions. Threshold crossing guarantees neither correctness nor a bifurcation.

Phonetic category perception illustrates a marked classification change under continuous signal variation. Chang et al. (2010) found that boundaries of categorical responses in posterior superior temporal gyrus corresponded to psychophysical boundaries along the /ba/–/da/–/ga/ continuum. This illustrates a switch in category dominance rather than an automatic accuracy improvement. It also does not establish the exact MEM selection rule.

A second example concerns accumulating motion-direction evidence. In macaques, rising LIP neuronal activity predicted choice and reaction time, supporting a decision-termination threshold interpretation (Roitman & Shadlen, 2002). A continuous neural process can therefore precede a discrete response, including an erroneous response. A decision-termination threshold differs from a semblion-share threshold.

In perceptual learning, improved motion-direction discrimination was associated with changes in LIP without corresponding systematic improvement in MT sensory sensitivity (Law & Gold, 2008). This supports learning a better readout of available signals but does not establish a discontinuous “jump in correctness”. An analogous MEM prediction for language development is gradual strengthening of name-object associations followed by more reliable object selection. A child's first correct response does not establish abrupt concept formation.

We predict partial dissociations, accurate sound recognition before correct production, selecting an object by name before spontaneous naming, and subsequently using a sign for a new goal while reference knowledge remains intact. These are not rigid stages. Their sequence depends on experience, effector parameters and social responses. An appropriate test compares complete competence profiles over time, recognising that task failure can reflect memory, motor or attention demands.

## 14.3 When plasticity can be frozen

We distinguish the timescales of fast activation, short-term adaptation, consolidation and long-term development. A quasi-stationary approximation requires a window longer than the relevant relaxation time and shorter than appreciable parameter change.

$$\tau_{\text{rel}} \ll T_{\text{window}} \ll \tau_{\text{plast}}. \tag{64}$$

Near loss of stability, relaxation time may increase. In a nonnormal system, the inverse eigenvalue distance from the imaginary axis alone may also fail to describe the response. Actual decay of the propagator norm should therefore be investigated. For continuous equilibrium $\Xi_d^*(\Omega)$, an additional practical condition compares equilibrium displacement during relaxation with the size of the linear region.

$$\tau_{\text{rel}} \parallel H^{-1} \partial_\Omega F \dot{\Omega} \parallel \ll \ell_{\text{lin}}. \tag{65}$$

The condition assumes invertible $H$ and a smooth equilibrium family. It does not apply directly at a bifurcation. Parameter $\ell_{\text{lin}}$ describes the region where nonlinear error remains small. If no sufficiently broad window exists, analysis should use a time-varying propagator rather than a single frozen resolvent. This restriction matters especially where an abrupt developmental transition is proposed.

## 14.4 Development and reclosure

Reclosure denotes a change in the organisation that previously enabled a predictable return from action or reconstruction to recognition. An error can change the winning representation under fixed parameters, cross a basin boundary or cause slower memory reorganisation. These three mechanisms require separate measurements. They concern current selection, state dynamics and learning, respectively.

For slow memory change, we write a general rule consistent with the detailed updates above.

$$\Omega(t + \Delta t) = \text{Proj}_{\mathcal{D}_\Omega}\{\Omega(t) + \eta(t)\Phi_\Omega\big(h(t), b(t), n(t), e(t), E(t)\big)\}. \tag{66}$$

Set $\mathcal{D}_\Omega$ bounds the parameters, $e$ contains learning traces, $E$ comprises already available prediction errors, and $\Phi_\Omega$ composes the plasticity rules in Sections 5 and 7. It is not a new undefined meaning-assignment function. The corresponding operator $H(t)$ is recomputed from the dynamic derivative at current $\Omega(t)$. Adding an independent $H$ update to the weight update would count the same process twice.

We propose a common reentry parameter across phylogeny, development and current attention. This comparison axis is useful, but each scale requires a separate mechanism. Anatomical connection availability, maturation of connection effectiveness and momentary attentional change are different processes. Parameter $\lambda$ may summarise their function in a task without explaining their origin. Child development does not replay a sequence of contemporary species, and temporary reconstruction impairment is not evolutionary regression.

# 15 Communicative partners and cultural transmission

Individual ontogeny, changes in group conventions and selection of inherited predispositions are distinct processes. Extending a learning simulation does not automatically produce a model of language evolution. Cultural transmission requires new learners and a transmission mechanism. Biological evolution requires inheritance, variation in reproductive success and variability. Separating these levels enables a more specific question about which architectural properties facilitate sign-system acquisition and which sign-system properties persist through successive transmission.

We describe cultural transmission by convention distribution $\mathcal{K}_k$ in a group or generation of learning agents. A convention includes form frequencies, referents and construction patterns. The next group receives only a limited sample of observable predecessor interactions, without copying their memory parameters. The expression

$$\mathcal{K}_{k+1} = \mathcal{T}(\mathcal{K}_k, \text{interaction samples}, \text{learning}, \text{innovations}) \tag{67}$$

provides a process framework implemented concretely by iterated learning in the described environment. Changes may favour more distinguishable forms, frequent constructions and schemas that describe many events economically. Not every tendency must increase expressiveness. Limited samples may eliminate distinctions unnecessary for the tasks. The model should therefore measure learnability and communicative informativeness separately.

Kirby et al. (2008) showed that communicative structure can change cumulatively during transmission between learners. This provides a reference for the cultural level rather than evidence of a particular neural mechanism. A MEM implementation should compare transmission chains with populations of continuously interacting partners. The former emphasise sampling constraints, while the latter allow ongoing agreement on reference. This difference matters for understanding how conventions remain stable despite individual differences in semblions.

Evolutionary comparisons require a separate model of inheritance and architectural cost. We restrict the present question to which memory and connection properties facilitate sign learning with controlled parameter counts. Properties acquired during an individual's lifetime do not automatically result from biological selection.

Animal communication supplies intermediate cases. A restricted signal repertoire may refer to threat categories, direct attention and undergo social learning. Suzuki et al. (2016) reported findings interpreted as limited compositionality in Japanese tit signal combinations. This does not establish complete human syntax. It nevertheless matters that signal combination need not emerge simultaneously with the whole of human language. Research should examine a range of competences and their combinations instead of imposing a sharp boundary defined by scalar gain.

## 15.1 Formalising predictions of partner responses

Within the social loop, each agent retains its own MEM state $s^A, s^B$ and memory $\Omega^A, \Omega^B$. No shared semblion field is transferred directly between brains. Agent $A$ receives a receptor-accessible description of the partner's response $o^B$, such as a gaze change, pointing, movement or audible reply. It learns a model predicting that response following its own programme.

$$\hat{o}^{B|A}(t+\Delta t) = P_{\psi^A}\left(s^A(t), \Pi^A(t)\right), \qquad E^A_{\text{soc}}(t) = 1/2 \parallel o^B(t+\Delta t) - \hat{o}^{B|A}(t+\Delta t) \parallel_2^2. \tag{68}$$

$$\psi^A(t+\Delta t) = \text{Proj}_{\mathcal{D}_\psi}\{\psi^A(t) - \eta_{\text{soc}} \nabla_{\psi^A} E^A_{\text{soc}}(t)\}. \tag{69}$$

Function $P_{\psi^A}$ is a parametric transition model with weights $\psi^A$ belonging to $\Omega^A$. Index $B|A$ denotes $A$ predicting the response of $B$, rather than accessing the internal state of $B$. Coefficient $\eta_{\text{soc}}$ is the learning rate, and $\mathcal{D}_\psi$ the admissible weight set. The model can use the same predictive network as other action consequences. Error is computed only after a response arrives. Delayed responses require an appropriate temporal buffer to avoid assigning them to the wrong message.

Communicative closure requires both prediction agreement and goal attainment. A partner can behave perfectly predictably while consistently ignoring the sender, so low prediction error alone does not establish effective communication. We assess goal attainment through cost $J(\Pi|s)$ and the reference-identification task. The partner model expands predictions available during programme selection while motivation remains independently specified.

Linearising two agents and explicit transmission yields operator

$$H_{\text{dyad}} = \begin{pmatrix} H_A & C_{AB} \\ C_{BA} & H_B \end{pmatrix}. \tag{70}$$

Matrices $H_A, H_B$ describe the internal dynamics of the respective subsystems, and $C_{AB}, C_{BA}$ influences transmitted through signals and the environment. With delays, the block representation includes additional transmission variables or approximates a limited frequency band. A matrix containing only off-diagonal blocks describes coupling alone, not the pair's full stability. An agent's response prediction is internal to $H_A$ or $H_B$, whereas the pathway through another individual is external feedback. Both processes can be selectively perturbed.

## 15.2 Scope of evolutionary comparisons

We intend to investigate a transition from predominantly executive correction to reconstruction available for flexible action. Comparisons concern circuits and competences, rather than species ordered by one presumed value of $\lambda$. In a snail or another invertebrate, habituation, conditioning, stimulus prediction and feedback-pathway influences can be investigated. System simplicity or absence of mammalian cortex alone implies neither $\lambda = 0$ nor absence of representations or experience.

An appropriate comparative test identifies connections, reversibly disables them, preserves simple responses and examines delayed recognition or transfer. A species may have strong reconstruction in one modality and weak reconstruction in another. Comparisons among insects, fish, birds and mammals should therefore use comparable tasks and circuit-specific measurements. We do not present presumed reentry values as established biological results.

Species comparisons should concern identified circuits, comparable tasks and selective interventions. We assign no unmeasured values of a single global reentry parameter to species. The present experiment concerns individual learning rather than simulating biological evolution or intergenerational transmission.

# 16 Minimal computational experiment with three learning phases

## 16.1 World and learning history

We performed 30 independent runs using random seeds 1000–1029, excluding none. The world contains four object categories, four sign forms and four regulatory resources. Each modality has 12 dimensionless features normalised to unit root-mean-square (RMS) magnitude. These are synthetic features rather than images or acoustic waveforms. A learning agent interacts with a competent partner using a fixed convention. Category indices serve generation and evaluation and are not labels supplied to the learner.

Phase 1 comprises 60 observations of each category and modality, with Gaussian noise of standard deviation 0.20 before RMS normalisation. Four prototypes per modality are obtained by clustering with k-means++ initialisation and 25 cluster-averaging iterations. This replaces rules (10)–(11). The agent also observes resource changes caused by an object and learns their relationship to content activation. Cluster indices are matched to categories using the Hungarian algorithm only during evaluation, without contributing to learning. Signal segmentation and autonomous determination of category count lie outside this test.

Phase 2 comprises 400 episodes. Target frequencies are (0.4, 0.3, 0.2, 0.1). A scene contains the target and one random distractor. The learner receives their mean activation and one sign form without identification of the correct object. Connections in both directions are updated by (13), with $\eta_L = 0{,}12$, $\gamma_L = 0{,}002$, $\chi_{mn} = 1$, $\lambda_e = 0$, $\delta_{mn} = 0$ and $L_{\max} = B_m = 1$. Under these settings, trace (12) reduces to the current activation product, without retention or delay. Each step includes budget projection. Prototypes and associations are frozen after Phase 2.

Phase 3 comprises 600 interactions. Each samples one unit deficit among four resources. The repertoire contains four known form-emission programmes. The agent predicts resource changes through model $\psi$, updated by an exponential moving average with step 0.12, and selects the signal minimising the sum of squared remaining deficits plus action cost 0.01. Exploration probability is 0.15. The learned form prototype is emitted, recognised by the partner and followed by delivery of the corresponding resource. Learning consequences come from bodily variables rather than correct-response labels. Articulatory movements and new programmes are not learned in this test.

## 16.2 Explicit reconstruction map and controls

Let $U_F, U_C \in \mathbb{R}^{4 \times 12}$ denote matrices whose rows are learned form and content prototypes, and $x_F, x_C \in \mathbb{R}^{12}$ the available cues. Lower reconstructions $\hat{h}_F, \hat{h}_C \in \mathbb{R}^{12}$ constitute the dynamic state. In (6) we use inner-product similarity, $\alpha_s = 1$ and $\beta_b = \xi_v = 0$. Context and valence do not modulate current matching. Regulation contributes to Phase 3 programme selection. The experiment tests associations and reconstruction within this MEM reduction. Matching (6), priming (7), competition (8) and reconstruction (9) specialise to

$$s_g = 0{,}65x_g + \lambda_{\text{rec}}\hat{h}_g, \qquad u_g = U_g s_g/12, \qquad g \in \{F, C\}. \tag{71}$$

$$a_F = \mathrm{softmax}[(u_F + 3L_{FC}[u_C]_+)/0{,}2], \quad a_C = \mathrm{softmax}[(u_C + 3L_{CF}[u_F]_+)/0{,}2], \quad \hat{h}'_g = U_g^{\top} a_g. \tag{72}$$

Matrices $L_{FC}$ and $L_{CF}$ have dimension $4 \times 4$, with the first index denoting the receiving pool. The positive part acts elementwise. All four units are candidates without a hard selection threshold. Temperature is 0.2 and priming gain is 3. In the full variant, $\lambda_{\mathrm{rec}} = 0{,}35$, so fusion coefficients sum to one. Control $\lambda_{\mathrm{rec}} = 0$ with input gain 0.65 retains the recurrent variant's feedforward input, while the fusion-coefficient sum falls to 0.65. An additional control replaces 0.65 by 1 in (71) while retaining $\lambda_{\mathrm{rec}} = 0$. This separates input-amplitude and feedback-pathway effects.

We compare the full map with two nonrecurrent associative controls, ablation $L = 0$ and learning after random shuffling of form-scene pairs. Every condition preserves prototypes, memory size, data and eight updates from zero activity. Without recurrence, successive updates repeat the same readout. Only form is available during comprehension testing, and missing content contributes zero to matching. Each run tests 400 new noisy instances with noise standard deviation 0.35. Weights are frozen and activity reset before every trial.

For learning communicative consequences, an additional control uses an outcome history independent of the emitted signal. Both histories are then evaluated with the same signal-responsive partner policy. A simple associative model estimates a table of mean programme consequences by counting and receives exactly the same Phase 3 action-outcome history as model $\psi$. This control separates access to experience from the choice of update algorithm.

## 16.3 Results and uncertainty

Modal recognition accuracy after Phase 1 is 94.03% (95% bootstrap interval 89.12–98.78%). Table 2 reports comprehension after Phase 2 and request selection after Phase 3. Percentile intervals use 20,000 bootstrap samples with seed 20261104. Entire learning histories are sampled with replacement from the 30 runs. Paired comparisons compute within-history accuracy differences and resample these differences. The results package additionally reports Student's t intervals with 29 degrees of freedom for comparison.

Table 2. Accuracy in the minimal world. Means and 95% bootstrap interval bounds are percentages.

| Task and variant | Mean | 95% bootstrap CI |
| --- | --- | --- |
| Comprehension with full recurrent model | 78.23 | 72.16–83.82 |
| Comprehension without recurrence, input 0.65 | 78.68 | 72.88–84.08 |
| Comprehension without recurrence, input 1 | 78.68 | 72.88–84.08 |
| Comprehension without associations | 25.43 | 24.70–26.16 |
| Comprehension with shuffled pairs | 27.89 | 21.67–34.41 |
| Request with consequence model $\psi$ | 96.02 | 92.73–99.17 |
| Request with associative table and identical history | 96.02 | 92.73–99.17 |
| Request after learning independent outcomes | 28.49 | 20.29–37.08 |

The mean paired difference between the recurrent variant and either nonrecurrent control is −0.45 percentage points (pp). Both 95% intervals include zero, from −1.98 to 1.29 pp by bootstrap and −2.17 to 1.27 pp using Student's t distribution. Choices changed for at least one cue in 20 of 30 histories, totalling 422 of 12,000 choices. Accuracy changed in 17 histories because choice changes cancelled in the aggregate in three histories. Accuracy differences ranged from −13.25 to 18.00 pp, with standard deviation 4.59 pp. The nonrecurrent controls made identical choices. With no content input, positive scaling of form input multiplies all its logits by a common factor and preserves category ordering.

Mean content reconstruction error (MSE) is the mean squared difference between the reconstructed pattern and the clean pattern of the correct category, averaged over features and cues. It was 0.3255 with recurrence and 0.2672 in the matched-input control. The paired difference was 0.0583, approximately 22% of the control mean (95% bootstrap interval 0.0242–0.0956). Recurrence reduced error in 11 of 30 histories. The unit-input control obtained 0.2718, a difference of 0.0537 against recurrence (95% bootstrap interval 0.0271–0.0835). Request accuracy was identical for both models trained on the same history. Ablations confirm the contribution of learned associations and action-contingent consequences.

The baseline accuracy-difference bootstrap interval, −1.98 to 1.29 pp, lies within an illustrative ±2 pp margin considered after analysis. A formal equivalence assessment requires prespecifying the margin and procedure in light of the task's error cost.

In separate diagnostics using the second set, seeds 1030–1059, we assessed frozen associations at $\lambda_{\mathrm{rec}} = 0$. Each of the four categories contributed equally. Cues based on clean generator patterns were compared with noisy counterparts.

**Limits of the learned map.** In the second set, with equal category weighting during evaluation, clean generator form patterns yielded 80.83% accuracy and noise 0.35 yielded 80.18%. Twelve histories correctly mapped all four categories, while fifteen misassigned one category. The rarest category was incorrect in 13 of 30 histories, and the most frequent in none. This indicates a limitation originating during association learning. Isolating readout benefits requires comparisons of well-learned maps, for example after balancing training frequencies and checking every category with a clean cue.

Accuracy in this task depended primarily on how associations had been learned. Comparing readout algorithms with shared weights separates this influence from recurrence. Future tests should assess map quality before comparing readouts and report category-specific accuracy.

Broader studies can additionally measure conditional mutual information between content available to the sender $C_A$ and message $U$ given shared context $Z$.

$$I(C_A; U \mid Z) = \sum_{c,u,z} p(c,u,z) \log \frac{p(c,u \mid z)}{p(c \mid z)p(u \mid z)}. \tag{73}$$

Here, $p(c,u,z)$ is the joint distribution of these variables, with conditional distributions derived from that same distribution. These are analytical categories rather than training labels. We did not estimate this measure in the present test. Statistical dependence alone requires supplementary tests of signal usefulness and controls for side channels.

Here, retention of learned associations is assessed by reconstruction after activity is reset while weights are preserved. Retention of activation after cue removal is examined separately in Section 16.5. Generalisation concerns new instances of four familiar categories. Consolidation, forgetting over biological time, new roles and syntax lie beyond the simulations.

## 16.4 Learned Jacobian and reproducibility

We compute the local operator from the same map as the readout, at the fixed point elicited by each run's first test cue. We use at most 2000 updates to obtain a residual below $10^{-12}$. Cues are not selected for maximum nonnormality. Let $\mathsf{U} = \mathrm{diag}(U_F, U_C)$, let $\mathsf{S}$ be the block derivative of both softmax functions including temperature, and $\mathsf{D}_+$ the diagonal derivative of the positive part at the operating point. Then

$$G = \mathsf{U}^\top \mathsf{S}(I + 3L\mathsf{D}_+)\frac{\lambda_{\mathrm{rec}}\mathsf{U}}{12}, \qquad H = G - I. \tag{74}$$

Block matrix $L$ contains interpool connections without within-pool blocks. The state has 24 coordinates. Matrix $H$ is the Jacobian of an auxiliary relaxation equation with unit time constant, distinct from the logarithm of $G$. Discrete-map stability is assessed through the spectral radius of $G$. The maximum Frobenius difference between analytical and central finite-difference derivatives at step $10^{-6}$ is $4{,}02 \cdot 10^{-9}$, and the largest fixed-point residual is $8{,}44 \cdot 10^{-13}$.

For measure $\nu(H)$ in (40), with fixed RMS normalisation and $\epsilon_0 = 10^{-12}$, the median is $5{,}06 \cdot 10^{-5}$ and the range $7{,}48 \cdot 10^{-9}$–$0{,}123265$. Values exceed $10^{-6}$ in 23 of 30 runs. This is a numerical convention rather than a biological threshold. After association ablation, the commutator vanishes to numerical precision, with maximum $\nu < 9{,}66 \cdot 10^{-18}$. The largest spectral radius of $G$ is 0.888713, indicating locally stable points. The maximum row-weight sum is $1 + 2 \cdot 10^{-16}$.

For first cues, the median $\nu(G)$ is 0.799. Shifting by the identity matrix preserves the commutator numerator, while normalisation distinguishes $\nu(G)$ from $\nu(H)$. The median $\| G \|_2$ is 0.0525, and median $\rho(G)$ is 0.0338. At a typical fixed point, small disturbances decay strongly in the first step. High relative nonnormality therefore coexists with a small absolute norm and does not independently predict amplification. The maximum $\max_{1 \le k \le 8} \| G^k \|_2$ has median 0.0525 and largest value 1.569, exceeding one in one of 30 runs. Numerical abscissa $\omega(H)$ has median −0.952 and maximum 0.156.

For each history's first cue, we also computed product norms $\| G_{k-1} \cdots G_1 \|_2$ for $k = 2, \ldots, 8$, where $G_j$ is the map derivative after $j$ updates from zero. Starting at $j = 1$ avoids the positive-part kink in the initial content state. The maximum exceeded one in 3 of 30 trajectories and reached 2.297. Across the complete interval from state 1 to state 8, the largest norm was 0.506. The greatest distance between the eight-step state and the fixed point was 1.773. These diagnostics concern small state disturbances under a fixed signal. Accuracy after eight steps is a separate outcome.

We next computed every fourth cue, starting with the first. The maximum product norm exceeded one for 339 of 3000 cues (11.30%), with at least one such trial in 22 of 30 histories. For fixed-point Jacobian powers, the corresponding values were 100 of 3000 (3.33%) and 13 histories. Across all 12,000 cues, growth occurred in 1306 trajectories (10.88%, 25 histories) and 367 fixed points (3.06%, 15 histories). Every point in this summary reached a residual below $10^{-12}$. Testing one cue gives a similar trial-level frequency but underestimates the number of histories with at least one amplification event. With a small typical norm under baseline settings, recurrent readout usually remains close to associative readout, although exceptions occur. This operating point provides limited evidence about stronger feedback. We did not estimate the relationship between amplification and cue-specific response correctness.

The MEM reproducibility package contains code for Sections 12 and 16, seeds, learned weights, history-level results and cue-specific norms. The next section describes parameter sweeps and tests with signal removal.

## 16.5 Signal amplitude recurrent gain and message correction

In tests with frozen weights, we replace 0.65 in (71) with independent input gain $\alpha_{\text{in}}$ and replace 3 and 0.2 in (72) with $\lambda_L$ and $\tau_c$. This gives a sweep over input gain $\alpha_{\text{in}} \in \{0{,}15; 0{,}65; 1{,}30\}$, recurrent feedback $\lambda_{\text{rec}} \in \{0; 0{,}35; 0{,}65; 0{,}90\}$, priming gain $\lambda_L \in \{1{,}5; 3; 6\}$ and competition temperature $\tau_c \in \{0{,}10; 0{,}20; 0{,}40\}$. Gaussian-noise standard deviation before RMS normalisation is 0.35 or 0.70. Cue gain is applied after normalisation, changing input amplitude, while noise changes feature-vector direction. Fusion coefficients may sum to a value other than one. Every variant has a $\lambda_{\text{rec}} = 0$ control with identical other parameters, weights and cues. Parameter $\lambda_L$ also scales interpool interactions in the nonrecurrent map, which control matching accounts for. Values are dimensionless. Settings cover reduced and doubled input and priming relative to baseline, stronger feedback and changes in competition sharpness in both directions.

For each of the 216 parameter-noise combinations, we computed 400 trials across the 30 histories in Section 16.1. In a second set using seeds 1030–1059, we repeated 36 combinations selected for one-factor comparisons around baseline. In the continuous protocol, one form remains available throughout the readout window. In the interrupted protocol, it is available at step 1, input is zeroed at steps 2–4, and from step 5 the partner supplies a form referring to one of the other three objects sampled uniformly. Readout after step 4 measures retention of the initial content, and readouts after steps 5 and 8 measure acceptance of correction. We also record persistence of the old response despite correction. In the blank protocol, input remains zero from the start. In the new tests, an ambiguous maximum share, with the two largest shares differing by no more than $10^{-12}$, means no response. Section 16.3 retains the original argmax rule resolving ties by index. A maximum share of at least 0.70 additionally counts as crossing a descriptive activation cutoff. Softmax shares require calibration before being interpreted as confidence.

Softmax distributes shares summing to one across four categories even without a cue. The largest share measures one category's relative dominance and alone cannot distinguish external evidence from internally driven dominance. The activation cutoff should therefore also be calibrated on blank trials, using an input-channel evidence measure before feedback is added or introducing an explicit “no signal” state.

**Continuous signal and local dynamics.** At input gain 0.65, temperature 0.20 and priming gain 3, increasing $\lambda_{\text{rec}}$ from 0.35 to 0.90 increased the fraction of trajectories amplifying state disturbances from 10.55% to 19.16% in the second set, and from 10.88% to 20.34% in the first. With strong recurrence, doubling priming from 3 to 6 reduced this fraction to 12.47% in the second set. Increased coupling can thus shift trajectories into saturated competition, where softmax derivatives decrease. This mechanism is consistent with the reduced amplification frequency. At $\lambda_{\text{rec}} = 0{,}90$, $\lambda_L = 3$, mean MSE was 0.397 versus 0.278 in the matched-input control (difference 0.119, 95% bootstrap interval 0.065–0.174). With weak input 0.15, continuous-readout accuracy fell to 70.51% versus 80.33% in the control. Stronger feedback measurably affects dynamics here, while mean task performance depends on amplitude and evaluation criterion.

**Gap and correction.** In the second set, at input gain 0.65, temperature 0.20 and priming gain 3, increasing recurrence from 0.35 to 0.90 raised post-gap accuracy from 71.74% to 76.52% but reduced correction accuracy after step 8 from 71.64% to 13.04%. The latter variant still selected the previous object in 71.85% of trials. Doubling both cue amplitudes under strong recurrence raised correction accuracy to 58.07%, while doubling priming alone at input 0.65 gave 14.57%. Increasing temperature from 0.20 to 0.40 under the same feedback raised correction accuracy to 18.52% at the cost of post-gap retention (69.39%). With no signal from the start, 25 of 30 histories with strong recurrence and baseline input, priming and temperature exceeded the 0.70 activation cutoff at step 4. High activation can therefore arise from map dynamics without task information. In a robot, this cutoff should be linked to confirmation that a message is present.

**Table 2a.** Selected results in the second set at noise standard deviation 0.35. Accuracy and activation-cutoff crossings are percentages. Steps denote readout times.

| Variant | $\alpha_{\text{in}}$ | $\lambda_{\text{rec}}$ | $\tau_c$ | $\lambda_L$ | Continuous (8) | MSE (8) | Retention (4) | Correction (8) | Blank cutoff (4) |
| --- | --- | --- | --- | --- | --- | --- | --- | --- | --- |
| Feedforward control | 0.65 | 0.00 | 0.20 | 3.0 | 80.33 | 0.278 | 0.00 | 79.97 | 0.00 |
| MEM | 0.65 | 0.35 | 0.20 | 3.0 | 78.44 | 0.348 | 71.74 | 71.64 | 36.67 |
| MEM | 0.65 | 0.90 | 0.20 | 3.0 | 77.98 | 0.397 | 76.52 | 13.04 | 83.33 |
| MEM | 0.15 | 0.90 | 0.20 | 3.0 | 70.51 | 0.542 | 66.22 | 11.83 | 83.33 |
| MEM | 1.30 | 0.90 | 0.20 | 3.0 | 79.01 | 0.359 | 78.89 | 58.07 | 83.33 |
| MEM | 0.65 | 0.90 | 0.20 | 6.0 | 79.73 | 0.374 | 77.87 | 14.57 | 83.33 |
| MEM | 0.65 | 0.90 | 0.10 | 3.0 | 78.97 | 0.363 | 79.28 | 11.62 | 86.67 |
| MEM | 0.65 | 0.90 | 0.40 | 3.0 | 75.55 | 0.414 | 69.39 | 18.52 | 60.00 |
| Reset on correction | 0.65 | 0.90 | 0.20 | 3.0 | — | — | 76.52 | 77.39 | — |
| Associative latch | 0.65 | 0.00 | 0.20 | 3.0 | — | — | 80.33 | 79.97 | — |

Note. Without recurrence, retention 0.00 means no readout when activations tie. Shares of 0.25 under zero input produce 0.00% crossings of the 0.70 cutoff. A dash denotes a quantity not assessed. Both controls know when correction occurs.

We also tested resetting both reconstructions immediately before step 5 while preserving weights and strong recurrence. In the second set at noise 0.35, correction accuracy after step 8 increased from 13.04% to 77.39% (paired difference 64.35 pp, 95% bootstrap interval 54.39–73.39 pp). We added a simple associative latch holding the first cue's readout until correction was registered. It achieved 80.33% after the gap and 79.97% after correction. The associative latch and reset receive the same information about signal-change timing. The reset effect links correction difficulty to the state left by the first cue. Recurrence has no demonstrated advantage over simply holding the readout in this protocol.

The full grid, history-level data and scripts are supplied in the accompanying MEM reproducibility package. Table 2a presents selected cross-sections. Comparison intervals use whole-history bootstrap as in Section 16.3. They are descriptive intervals without multiple-comparison adjustment. Results concern frozen readout of synthetic features and familiar categories.

The largest observed advantage of recurrent continuous-signal readout in the parameter sweep was 1.77 pp. This was a maximum selected from the grid and subject to upward selection bias. In the planned replication series, none of 12 recurrent configurations outperformed its matched control at either noise level. We additionally tested the best grid variant on the same new histories, with $\alpha_{\text{in}} = 1{,}30$, $\lambda_{\text{rec}} = 0{,}90$, $\tau_c = 0{,}10$ and $\lambda_L = 6$. The difference was 0.10 pp at noise 0.35 (95% bootstrap interval −0.13 to 0.33 pp) and −0.22 pp at noise 0.70 (−1.12 to 0.42 pp). Neither the sweep nor replication established a recurrence advantage in this task.

With fixed $\tau_c = 0{,}20$ and $\lambda_L = 3$, an additional amplitude-coupling sweep indicates that correction accuracy increases as input becomes stronger relative to feedback. For $\lambda_{\text{rec}} = 0{,}90$, increasing both cue amplitudes from 0.65 to 2.60 raised retention from 76.52% to 80.06% and correction accuracy from 13.04% to 73.74% without reset. For ratios $\alpha_{\text{in}}/\lambda_{\text{rec}}$ of approximately 1.86 and above, correction accuracy was 70.08–78.55%. The ratio organises this grid's results without defining a universal threshold.

An additional sweep independently varied initial-cue amplitude, gap length, correction amplitude, initial recurrent strength, and the magnitude and duration of recurrence reduction. In each set of 30 histories, we tested 180 configurations at each of two noise levels. Points 1–3 in the figure show the same interventions in both sets after three silent steps, with initial $\alpha_{\text{in}} = 0{,}65$ and $\lambda_{\text{rec}} = 0{,}90$. Correction was explicitly signalled. Settings changed at correction onset, after retention measurement. The MEM reproducibility package contains the full grid, results after subsequent signal removal and paired-comparison intervals.

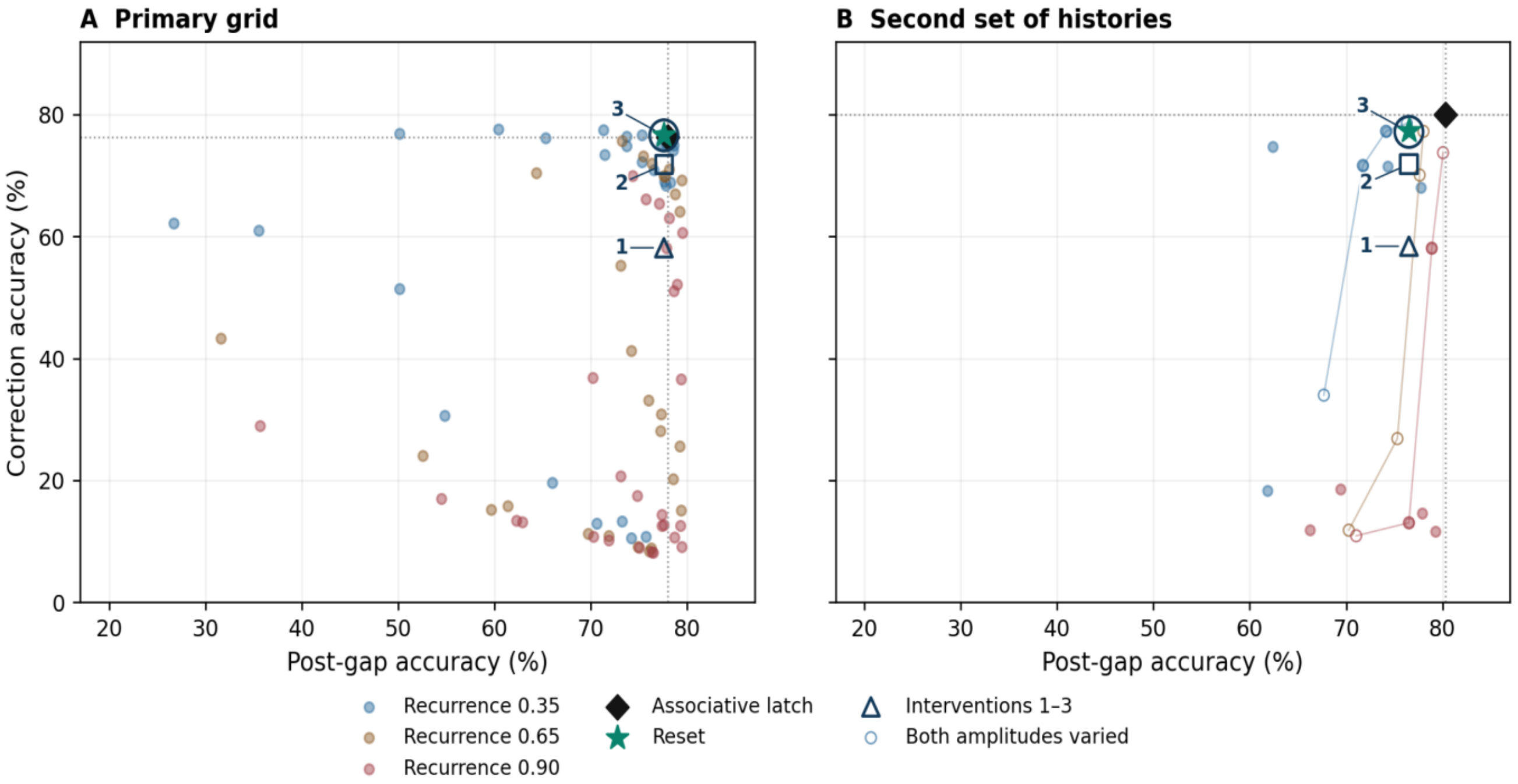

Figure 1. Retention after step 4 and correction accuracy after step 8 at noise 0.35. Panel A presents the primary grid, and B the second set of histories with selected settings and tests varying both amplitudes. In both panels, 1 doubles correction amplitude, 2 reduces recurrence to 0.35 for four correction steps, and 3 combines both interventions. Dotted lines mark the associative latch's performance in the corresponding set.

The spread in panel A shows that similar retention can coexist with very different correction accuracy. Panel B tests selected settings on independent learning histories and therefore includes fewer primary-grid points. Points 1–3 can be compared directly because they represent the same interventions and readout scale. They align vertically in both panels because interventions begin after retention is measured. Combining stronger input with weaker feedback (point 3) increased correction accuracy from 12.68% to 76.58% in A and from 13.04% to 77.16% in B, close to reset performance. In the full additional sweep, some settings showed point-estimate advantages over the associative latch in A, but none improved one measure while preserving the other in B.

**Spontaneous activation and saturation.** With zero input from the outset, after convergence the 0.70 cutoff was crossed in 0 of 30 histories without recurrence, 16 at $\lambda_{\mathrm{rec}} = 0{,}20$, 23 at 0.35 and 26 at 0.50, 0.65 and 0.90. The observational unit is a learning history, since identical zero input and initial state produce the same trajectory within it. In the strong-feedback variant, winners across 26 histories were distributed 12:7:5:2 from the most to least frequent category, preserving the ordering of training frequencies 0.4:0.3:0.2:0.1. The median spectral radius of the reached state fell from 0.574 at feedback 0.20 to 0.0011 at 0.90, and the median norm of the content-pool softmax derivative fell from 1.50 to 0.00062. Small disturbances around the reached state are damped. This indicates saturation and persistence of a locally stable response in this map. With strong feedback, accuracy was 77.03% after 32 silent steps and 76.14% after convergence. All 12,000 trajectories in this variant reached locally stable fixed points. The test concerns reconstruction after signal removal in a map without process noise or separate state decay.

In this protocol, prolonged content maintenance and rapid acceptance of correction required different operating conditions. State stability after signal removal favoured retention, while spontaneous cutoff crossings revealed the need to measure sensory evidence separately. The associative latch provides a reference for trials in which instruction changes are explicitly signalled.

### 16.6 Integration of temporally separated cues

Two independently noisy cues for the same category were presented at steps 1 and 4, separated by two silent steps. Compared methods shared weights and cue pairs. At noise 0.35, step-4 accuracy was 74.72% and 76.23% for recurrence 0.35 and 0.90, compared with 80.47% for accumulating two content-logit vectors and 80.21% for reading out the last cue. Logit accumulation also achieved higher accuracy at noise 0.70 and 1.00. With only the late cue available, strong recurrence achieved 28.87% at noise 0.35. This is consistent with the map entering saturation during silence before cue arrival. Both cues repeated information about the same category. Under this redundancy, logit accumulation was more effective than the tested recurrent variants.

## 17 Testable consequences and scope of falsification

### 17.1 Grounding and persistence

Grounding. Removing associations should bring referent selection close to 25% in this task. We obtained 25.43%. This is a task control rather than a MEM-specific signature.

Retention. With frozen weights, resetting activity does not erase knowledge. A biological test separating fast and consolidated memory requires distinct decay times and delayed measurements.

Knowledge and need. Changing the deficit should change request selection with a fixed vocabulary. Name recognition should be tested in parallel in a neutral task. Changes in that task measure unwanted mixing of regulation and content.

### 17.2 Reconstruction and the social partner

Reconstruction. At baseline under continuous input, the matched-input control had lower content error, MSE 0.2672 versus 0.3255, and the accuracy-difference interval included zero. These results do not support a recurrence benefit under this condition. When the signal disappears, stronger feedback can maintain content and impede updating. Section 16.5 tests both consequences and reset effects. Future functional comparisons should prespecify correction-error tolerance, the minimum useful improvement and maintenance cost relative to associative memory.

Partner. Action-contingent outcome histories produce approximately 96% correct requests in this world, whereas independent histories produce approximately 28.5%. Comparison with an associative table shows that this difference does not uniquely identify the MEM architecture.

Modality. After matching signal discriminability and scale, the same rules should learn form-content links in vocal and gestural channels. This tests an extension hypothesis. The two biological modalities have not been compared here.

### 17.3 Relations and operator function

Roles. Explicit participant assignment should distinguish role reversals and permit transfer to novel combinations. Controls require equal memory capacity. The present experiment does not test this property.

Nonlinear threshold. With exactly the parameters in (54), direction $(0,1)^\top$ and Euclidean metric, amplitudes below and above 0.174090 for $H_{\mathrm{nn}}$ lead to different final states. Threshold 0.585804 is the directional minimum for $H_{\mathrm{n}}$, rather than the threshold for the same cue.

Channel and noise. Relative nonnormality $\nu(G)$ determines neither local response strength nor readout accuracy. For first cues in the baseline test, its median was 0.799 while the median Jacobian norm was 0.0525. Section 16.5 shows that increasing priming and increasing recurrence can change amplification frequency in different directions. Attributing an effect to nonnormality requires an intervention separating directional-amplification changes from changes in spectrum, competition saturation and input signal.

Procedure. Adding an effective request programme can improve performance with a fixed vocabulary. A test should distinguish a missing procedure from incorrect prediction of the consequences of already available programmes.

These effects differ in status. Some control the implemented task, others are quantitative consequences of a specified model, and others are unperformed extension tests. Their combined profile is more discriminating than a single deterioration after ablation.

## 17.4 Extended tests of two regimes and reclosure

Three thresholds. The readout threshold depends on direction and response definition, the basin threshold on the full nonlinearity and the stability threshold on the local operator. Changing one need not shift the other two.

Response time. For the triangular example (43) at $k_{\mathrm{tr}} = 6$, the maximum occurs at dimensionless time approximately 0.943. Predicting EEG/MEG latency requires independently estimating a time unit and observation model. This number cannot arbitrarily be assigned milliseconds.

Saturation. For stable $H$, the negative cubic damping term in (52) alone produces decay according to (53). Persistent maintenance requires another feedback or nonlinear structure, as tested by (54) and the example in Section 12.7.

Content specificity. Correct form-scene pairs yield approximately 78% comprehension in the present test, while shuffled pairs yield approximately 28%. Learned reconstruction without appropriate associative structure is insufficient.

Modal integration. Nonadditivity contrast (63) should vanish in a linear additive control. Dependence on the disabled feedback pathway provides a stronger criterion than an interaction alone.

Interagent transfer. Transmitting a new convention requires learning by a new receiver with its own history controlled. The competent partner in the present test does not demonstrate cultural transmission.

Neural studies must fit relaxation times and observation matrices to independent data and then predict responses to new perturbations. EEG/MEG provide temporal resolution, while circuit interventions test causal dependence. None directly measures the entire operator $H$.

# 18 Explanatory scope and mechanism identifiability

## 18.1 What it means to explain the emergence of competence

Explaining competence requires linking learning history, memory structure and behaviour. The minimal results show learning of associations and communicative consequences with accuracy close to the controls. The gap test separates content maintenance from updating after correction. A control holding the last readout remains effective. Recurrence's specific contribution should be tested where successive partial cues supply different content components and simply storing one readout is insufficient.

A tensor product is one way to preserve role assignment, and an eligibility trace one method for learning delayed relationships. Other mechanisms can meet the functional requirements. Comparisons of capacity and generalisation are needed before biological necessity can be inferred from a construction alone.

## 18.2 Equivalent descriptions and choice of norm

The same observed response can have more than one internal implementation. Under invertible coordinate change $\delta\Xi_d{}' = P\delta\Xi_d$, the operator transforms as

$$H' = PHP^{-1}, \qquad B' = PB, \qquad C' = CP^{-1}. \tag{75}$$

The input-output transfer function then remains unchanged, while nonnormality in the ordinary Euclidean norm may change if $P$ is not unitary. This is especially relevant when comparing neuronal activity, receptor readings and regulatory variables with different units. Rescaling a resource from absolute units to percentages should not itself imply changed linguistic ability. The norm must be related to a physical interpretation or unambiguous standardisation.

Coordinate changes must transform both the metric and the entire nonlinear field, as in Section 12.6. In the lexical experiment, RMS scale and feature coordinates were fixed before learning and retained across controls. Interpretation of the reported nonnormality depends on this condition.

Behaviour alone also fails to identify memory structure uniquely. Internal simulation measurements and controlled biological interventions are therefore needed. If two models produce the same response distribution but different reconstruction trajectories, an experiment should perturb reconstruction while preserving input and response execution. Explanations gain strength by predicting intervention effects not previously fitted to the data. Correlation between a dynamic measure and performance is a weaker criterion.

## 18.3 Learning world models and the arbitrariness of objectives

The designer specifies resources, tolerances and action consequences. These assumptions must be shared by the compared models. In Phase 3, cost follows from the observed deficit, and no advantage over a simple control with the same history emerged.

Homeostatic regulation has previous formalisations, including Keramati and Gutkin (2014). This synthesis concerns its integration with MEM memory and reconstruction. The current test does not isolate the benefits of that integration relative to the entire class of reinforcement-learning models.

# 19 Discussion of the structural dynamic and functional synthesis

## 19.1 Continuity with semblion theory

The shared intuition is that a name activates memory resources shaped by experience, without necessarily encoding every detail of the referent. The minimal test examines this relationship at prototype level rather than as a fully embodied concept.

Differences in memory and context can cause misunderstandings, and supplementary cues can reduce them. A repair model nevertheless requires genuinely learning partners and changing conventions. The partner with fixed knowledge in Section 16 does not implement this extension.

Abstraction can be modelled by generalising relations. The present word test has not derived the origins of mathematical concepts or unbounded composition.

## 19.2 What dynamic analysis adds

Dynamic analysis distinguishes the existence of a stored structure from the possibility of activating it. The examples establish response dependence on direction, metric and nonlinearity. The learned Jacobian at baseline generally strongly damps small disturbances. Considering all cues increases the number of histories with at least one amplification event. Parameter effects on norms and accuracy are assessed separately, since amplifying an arbitrary small disturbance does not establish correct content readout.

A semblion, an eigenvector and a resolvent singular vector remain different objects. Representational identity follows from memory history and function rather than the maximum of a spectral measure.

The model can be simulated digitally. Assessing a neuromorphic substrate requires separate cost and accuracy measurements. The phenomenal status of representations remains an independent hypothesis.

## 19.3 Usefulness of MEM and reaction-time calibration

The model connects content recognition, memory reconstruction, action selection and evaluation of consequences for the organism and partner. It distinguishes misrecognising a command, recognising it correctly while lacking an appropriate programme, and selecting a correct programme whose execution fails to produce the expected outcome. These distinctions correspond to representations and associations in Sections 3–6, procedural gap (22) and the consequence model in Section 15.1. In Section 16.3, learned associations increase recognition accuracy from approximately 25% to 78%, while request success depends on the connection between form and partner response. Reconstruction benefits should be examined in tasks temporarily lacking sensory information. The two associative controls in Section 16.2 provide reference points.

**Measurements in humans and animals.** A human task can use an instruction referring to one of several objects. An animal task can use a learned signal directing the subject towards a resource, location or action. Both should separately record cue onset, referent selection, response onset, correction and goal attainment. Comparing complete, partial and interrupted stimuli tests whether correct responses use current information or content recalled after cue offset. Independently manipulating need while preserving the cue tests whether content readout, programme selection or both change. Accuracy, time and action consequences are directly observable. Sensory-field pattern activation, relaxation time and feedback-pathway effectiveness require activity measurements and an observation model. Attributing a contribution to a pathway requires controlled comparison or perturbation, as in Sections 13.1, 17.4 and 18.2.

**Measurements in an embodied robot.** Values $x$ and $y$ from Section 3 can be recorded from cameras, microphones, touch sensors, joint encoders and internal-state sensors. Regulated vector $n$ from Section 7 should be estimated after calibrating readings $y$. Robot examples include estimated energy reserves, actuator temperatures and remaining allowable load capacity. Signal, internal readout and effector timestamps should share one clock. We separately record command completion, availability of decisive information, movement onset and goal confirmation. Acquisition, decision and execution times can then be compared under identical sensory conditions. The robot can additionally log $a_m$, active connections and predictions $P_{\psi_A}$, allowing the selection mechanism to be checked before execution.

**Table 3.** Variable calibration and measurements required to evaluate MEM's usefulness.

| Variable and location in the article | What to measure and how | Range or selection criterion |
| --- | --- | --- |
| Inputs $x, y$, state $n$, bounds $n_r^{\min}, n_r^{\max}$. Sections 3 and 7, (1)–(4), (18)–(19) | Easy in a robot after sensor synchronisation and calibration. In organisms, availability depends on the physiological variable. Noise, delay and state-estimation error are measured separately. | Tolerance ranges are determined for the organism or platform. Physical-unit readings are recorded alongside normalised features. |
| $a_m$, $\tau_c$, $L_{mn}$, $\lambda_L$, $B_m$. Sections 4–6, (7)–(8), (13), (17) | In a robot, log activation shares, choice accuracy and row-weight sums. In biology, estimate pattern discriminability from independent readout. Effective weights require identification. | At the RMS scale in Section 16, we propose comparing $\tau_c \in \{0{,}1; 0{,}2; 0{,}4\}$ and $\lambda_L \in \{0; 1{,}5; 3\}$. Initially, hold $B_m = L_{\max} = 1$ fixed. Zero provides a no-priming control. |
| $\lambda$ in (9), $\lambda_{\mathrm{rec}}$ in (71). Sections 4, 7.1 and 16.2 | In a robot, compare correct-object readout, reconstruction error and false reconstructions after cue removal. In organisms, estimate reconstruction effectiveness from pattern dynamics and behaviour. | The fusion range is $0 \leq \lambda \leq 1$. At the scale in Section 16, initial tests can investigate $\lambda_{\mathrm{rec}} \in \{0; 0{,}15; 0{,}35; 0{,}55\}$. At every level, use a matched-input nonrecurrent control and a unit-input control. |

| Variable and location in the article | What to measure and how | Range or selection criterion |
| --- | --- | --- |
| Trace $e_{mn}$, retention $\lambda_e$, delay $\delta_{mn}$. Section 5, (12)–(13) | Record the interval between the signal and the available consequence. Estimate the effective association window by manipulating this interval. | In Section 16, $\lambda_e = \delta_{mn} = 0$. For delayed conditions, test $0 \leq \lambda_e < 1$ and delays that are multiples of $\Delta t$. For $\lambda_e > 0$, the trace-decay time is $-\Delta t/\log \lambda_e$. |
| $k_{\mathrm{rp}}$, $\Theta_m^{\mathrm{rp}}$, $T_{\mathrm{rp}}$, $H$, $G$. Sections 7.1, 11–12 and 16.4, (24), (47)–(51), (74) | Vary cue strength and direction. Measure true and false readout-threshold crossings and maintenance after stimulus removal. Derive the Jacobian and thresholds from dynamics in a fixed metric. | For subcritical operation, choose verified points at which readout crosses threshold while rest remains locally stable, with $\rho(G) < 1$ for a discrete map or $\alpha_{\mathrm{sp}}(H) < 0$ for a continuous model. If a common task-specific interval exists, seek it below $k_{\mathrm{lin}}$ and near or above $k_{\mathrm{eff},m}$. |
| $\Delta t$, readout-step count and $\tau_{\mathrm{rel}}$. Sections 3, 14.3 and 16.2–16.4 | Intervals are easily measured in logs. Estimate relaxation time from stimulus responses. Also examine Jacobian-product norms before readout. | Eight steps provide the reference from Section 16. Proposed test windows are 4, 8 and 16 steps. Obtain physical times from measured $\Delta t$ and compare dynamics with actual input delays. |
| $J$, $Q = -J$, $\theta_Q$, $K$ and $P_{\psi_A}$. Sections 7 and 15.1, (21)–(22), (68)–(69) | Executed programmes, partner responses, resource changes and goal correctness are readily logged. Compute prediction error on trials involving new partners. | Set threshold $\theta_Q$ in the chosen cost units. Select horizon $T\Delta t$ to include typical response and consequence-observation times. Specify delay, error and clarification costs for the task. |

These test sets define a calibration plan. Reconstruction coefficient 0.35, competition temperature 0.2, priming gain 3 and eight steps were operating points in Section 16. Other values are proposed comparisons. Affective modulation coefficients in (23)–(24) require separate trials manipulating needs. Association-learning step 0.12 and decay 0.002 per update in Section 16.1 provide plasticity references. Their choice should account for new-command acquisition and retention of earlier commands after partner changes. Selecting a readout threshold requires prespecifying the relevant content channel, measurement scale and allowable false-reactivation rate. Test decay during rest or reset, and controllable extinction or updating of the appropriate content during maintenance after partner correction.

Section 16.5 refines the initial ranges in Table 3. At the scale of this test under continuous input, comparisons begin with $\lambda_{\mathrm{rec}} = 0$ and 0.35. Settings 0.65 and 0.90 assess maintenance costs, especially under frequent correction. With strong feedback, tests doubling input amplitude $\alpha_{\mathrm{in}}$ are separated from tests doubling priming $\lambda_L$. These manipulations had different consequences under correction, so activation amplitude alone cannot replace accuracy assessment. A robot can measure time to the first correct readout, stale-goal frequency, reset effectiveness and readouts without a signal. If the partner signals change, compare reset with an associative readout held until the next message. Human and animal counterparts measure responses to the previous cue after an unambiguous signal change and their dependence on gap length. Grid ranges and step windows refer to simulation scale. Operational values require task-specific measurements.

Table 3 gives initial calibration values, including priming ablation and denser sampling of weak feedback. Section 16.5 uses a different grid to investigate stronger interactions up to $\lambda_L = 6$ and $\lambda_{\mathrm{rec}} = 0{,}90$.

**Choosing when and how to respond.** After each step, a robot can compare programmes $\mathcal{P}_t$ for executing a command, briefly waiting for data, checking the environment or requesting clarification. Value $Q$ includes predicted programme consequences from (21). A task-specific implementation can include time, erroneous-movement and additional-interaction costs. The readout-confidence gate in Section 4 is calibrated separately from value threshold $\theta_Q$. Reliable referent readout combined with adequate programme value permits movement onset.

Conflicting candidates can prompt scene checking or clarification. When $K = 1$, a separate procedure may obtain help or postpone execution. Decision-step count can therefore depend on signal quality, error cost and expected partner-response time.

Parameter selection proceeds in two stages. First, we estimate sensor, effector and partner-response times and calibrate the readout threshold using known referents. We then compare policies on shared trials involving new objects, partial occlusion and partners with different delays. Correct execution requires confirmed selection of the correct object, action and spatial goal before a deadline. One selection rule minimises mean time to correct confirmation, capped at the task deadline, subject to a minimum accuracy and maximum erroneous-execution rate. Trials lacking correct confirmation receive the deadline as their time in this measure. We also report clarification requests, erroneous executions, incomplete trials and the 95th percentile completion time for completed tasks. Uncertainty intervals should account for repeated trials involving the same partners or learning histories.

An example trial uses “pass the red container to the partner on the left” with partially occluded objects. The robot records agreement between reconstructed content and observation, role assignment according to Section 9, readout time and transfer confirmation from Section 15.1. At a 25 ms decision step, windows of 4, 8 and 16 steps correspond to 100, 200 and 400 ms of computation. Perceptual, movement and partner delays are measured separately. If longer readout or clarification improves confirmed accuracy under the same deadline, it can be enabled for that ambiguity class. If a shorter window meets the criterion, decision time can be reduced. Analogous human and animal measurements test how learning history, partial cues and need state shift the trade-off between time and action correctness.

# 20 Conclusions

The MEM extension integrates form-content reference learning, regulation and message selection under a bounded weight budget. In the minimal task, requests were adapted to needs, while reference accuracy depended on learning history. With clean cues, all four categories were correctly assigned in 12 of 30 histories and one category was misassigned in 15. Errors most often involved the rarest category. Accuracy near 80% for both clean and noisy cues indicates that learned-association quality was the main limitation under the tested conditions. Associative controls achieved similar accuracy. At baseline, recurrence increased mean reconstruction error, and the Jacobian norm at a typical fixed point was small. Section 16.3 assesses association quality, accuracy and reconstruction error, while Section 16.4 assesses local damping.

Distinguishing two closure regimes and three thresholds organises dynamic analysis. The radial model requires an explicit metric and nonlinear threshold estimation. The elementwise discrete model with activation function $\tanh(z + z^3)$ permits coexistence of stable rest and a stable active state. The linguistic experiment instead uses softmax category competition. Parameter sweeps reveal distinct effects of input amplitude, priming and recurrence. Strong recurrence maintains post-gap readout but can preserve an outdated instruction. Reset at an explicitly signalled correction reduces this cost, while simple associative memory remains an effective reference. Sections 12.6–12.7 test nonlinear thresholds and bistability, and Section 16.5 tests retention, correction and reset.

MEM's usefulness here lies in separating the causes of similar behaviour. A correct response may arise from a well-learned sign-content link, simple decision storage or reconstruction of a representation available for a subsequent task. In a simple situation, all mechanisms may select the same object. Their consequences emerge when the question changes, the partner corrects an instruction or action requires a detail unnecessary at the first readout. Explanatory value therefore depends on predicting behaviour after such changes and selective interventions. In Section 16.5, activity reset and storage of the last readout produced similar correction accuracy through different mechanisms.

When correction timing was explicitly signalled, strengthening the corrective cue while temporarily reducing recurrence increased correction accuracy from approximately 13% to 77% in the second history set. Retention was measured before intervention. This simulation omitted separate state decay, inhibition and conduction delays. Measuring time to a correct decision change under a minimum-retention constraint and a limit on responses without signals will test whether a similar trade-off occurs when these mechanisms are included. Figure 1 in Section 16.5 compares fixed-feedback and intervention effects.

## 20.1 Predictions unsupported by the present simulations

The hypotheses in this subsection were not tested in Section 16.

For a system with separate relaxation times, inhibition and delays, we expect an interval in which content survives a gap while a reliable correction changes its influence on decisions. Faster decay may shorten the useful trace, while prolonged maintenance may preserve an outdated interpretation. Additional loops may broaden this interval by selectively maintaining task-relevant content. They may also narrow it by maintaining erroneous candidates or responding too slowly to correction. The retention-correction trade-off in Section 16.5 provides a reference.

The most demanding reconstruction test arises when a later cue changes how an earlier one must be used. The instruction “pass the red container”, supplemented after scene occlusion by “the one that stood behind the cup”, requires preserving a spatial relation potentially unnecessary at first readout. If reconstruction restores reusable content, we predict that selectively weakening it during the gap will impair feature-relation binding while preserving recognition of each cue separately. A decisive comparison will involve regulated recurrence and a model storing and updating structured evidence about objects. Both should receive the same data, memory budget and instruction-change information. If they perform similarly even on novel feature-relation combinations, the functional justification for reconstruction cost in this task class will weaken. Logit accumulation's advantage for repeated cues in Section 16.6 defines a control for future complementary-cue tests.

Memory usefulness also depends on the stakes of action. The same message, “stop”, can denote the same instruction even though delay is harmless in one situation and dangerous in another. MEM separates instruction recognition from action urgency and from the effect of affect on content availability formalised in (23)–(24). We predict that changing need under an identical message may change the decision and its timing while recognition accuracy is preserved. If content readout also changes, comparison with a variant lacking affective modulation of reconstruction will help localise the effect. This supplies a concrete robot-design objective. The system should respond to urgency while retaining the ability to verify the source of its evidence and whether the partner has withdrawn it. Phase 3 links request selection to deficit (Sections 16.1 and 16.3), while affective influences on reaction time remain for future testing (Section 7.1).

For humans and animals, this programme connects behaviour with the organisation of the processes producing it. The MEM hypothesis of phenomenal experience assigns significance to a particular organisation of reconstructed modal content and its coupling to interoception. Communicative success alone supports an inference about task competence. Testing the phenomenal hypothesis additionally requires separating feedback-pathway and interoceptive-state effects while preserving signal reception and response ability. In humans, action accuracy can be compared with experience reports and pattern-reinstatement measurements. Analogous animal and robot tests can compare reconstruction and regulation functions. MEM is especially demanding where behaviour remains the same while the joint influence of past experience, current signals and bodily state on content availability changes. Sections 16.2–16.3 measure recognition and request selection. The phenomenal hypothesis requires separate reentry and interoception tests beyond this article's scope.

Language allows an absent object or anticipated consequence to motivate joint action. In MEM, a name activates a semblion shaped by experience, and conversation lets partners check whether reconstructed contents suffice for coordination. Two people can respond correctly to the same word while understanding it somewhat differently. The difference matters when circumstances change and reference must be jointly established. A model with two learning partners could test whether autonomously detecting and repairing such discrepancies facilitates transfer of conventions to new contexts. This would test language as a means of jointly correcting action beyond recognising familiar signs. The learned request consequences under a fixed convention in Sections 16.1 and 16.3 provide a reference for that test.

The tests proposed in Section 19.3 link parameter selection to a measurable trade-off between retention, correction accuracy and action time. Role learning, syntax, transmission between learning agents and neural validation remain future tasks. Figure 1 in Section 16.5 shows the retention-correction trade-off, while Section 19.3 specifies action-time measurements for future trials.

## 20.2 Implications for applications

Evaluating MEM begins with checking learned-association quality, especially for rare categories. With strong feedback and zero input, 26 of 30 histories crossed the cutoff after convergence. Their winner distribution, 12:7:5:2, preserved the ordering of training frequencies 0.4:0.3:0.2:0.1. For command-following systems, this supports independently checking for an external signal before maintained or spontaneously reconstructed content influences action. With two repeated cues, logit accumulation outperformed the tested recurrent variants. Where successive signals repeat the same information, it therefore offers a simple implementation and a reference for more complex systems. These conclusions rest on clean-cue tests in Section 16.3, blank-input tests in Section 16.5 and readout comparisons in Section 16.6.

# Appendix A Feedback-channel closure and transient amplification

For two linearly coupled system components, we divide the state into higher activity $h_u$ and lower activity $h_l$. Matrices $H_{uu}$ and $H_{ll}$ describe internal dynamics, while $H_{ul}$ and $H_{lu}$ describe interlevel influences. With zero direct forcing of the lower component and zero initial conditions, the Laplace-domain equations give

$$h_l(z) = (zI - H_{ll})^{-1} H_{lu} h_u(z). \tag{76}$$

Substitution into the higher-component equation yields

$$h_u(z) = [zI - H_{uu} - H_{ul}(zI - H_{ll})^{-1} H_{lu}]^{-1} B_u u(z). \tag{77}$$

The expression requires the stated inverses to exist. The term within brackets shows how the pathway through lower fields changes the higher level's effective response. Disabling either directional coupling eliminates the feedback term while a direct response may remain. This is more precise than identifying reentry with the resolvent. Feedback connections contribute to the operator's construction, while the resolvent describes their aggregate response within the chosen approximation. With multiple levels, analogous eliminations may produce frequency dependence difficult to replace by one constant weight.

The numerical example concerns the triangular operator in Equation (43) at $k_{\mathrm{tr}} = 6$. Both eigenvalues equal $-1$, although the maximum propagator norm in Equation (44) reaches approximately $2{,}27036$ at dimensionless time $t_* = 0{,}94281$. This system has unidirectional coupling, unlike the general circuit above, with $\dot{v}_1 = -v_1 + 6v_2$ and $\dot{v}_2 = -v_2$. Variables $v_1, v_2$ are activity deviations of two populations from baseline. The solution is $v_2(t) = e^{-t} v_2(0)$ and $v_1(t) = e^{-t}[v_1(0) + 6t\, v_2(0)]$. Initially, input from the second population can outweigh decay in the first. Later, the source weakens and both activities decay.

Provisionally, $v_2$ can be associated with an associative representation and $v_1$ with a lower sensory map. A partial cue, such as a name fragment, could activate an association and transient reconstruction of an object's appearance. Hennequin et al.'s (2012) cortical-network models provide a theoretical precedent for directional amplification without loss of stability. This is a modelling interpretation. The computation specifies no particular word, object or neural code.

Value $2{,}27036$ is the full propagator norm maximised over time and initial excitation direction. A particular stimulus channel may not attain it, and the result also depends on coordinate scaling. It implies neither 2.27-fold clearer imagery nor an equivalent accuracy increase. Model time is dimensionless. After choosing physical time unit $\tau_0 > 0$ corresponding to the decay constant, peak time is $t_{\mathrm{max,phys}} \approx 0{,}94281\tau_0$. Expressing it in milliseconds requires calibration.

The example shows how existing content can become transiently more available without changing memory parameters. After activation decays, a semblion can persist as consolidated connection organisation. Without a return pathway from $v_1$ to $v_2$, however, full reconstruction closure is not demonstrated. Autonomous maintenance requires an additional mechanism such as the bistability in Section 12.6. This appendix therefore illustrates reactivation amplification rather than a complete mechanism of recognition or conscious recall.

# Appendix B Unambiguous list of symbols and ranges

Each symbol denotes a quantity defined below or a local summation index. Time constants and continuous operators refer to physical time unless an example explicitly introduces dimensionless time. Before computing norms, receptor, representational and regulatory coordinates are standardised using fixed scales. The Euclidean norm is used in this rescaled space. Subscripted symbols do not rename the entire state, and the same letters used as summation indices are not state variables.

Notational consistency concerns core-variable meanings rather than identity of the entire symbol set with the source article. The extension introduces, among others, $\Xi, \Omega, G, H, \mathcal{R}, \mathcal{L}_{\mathrm{rp}}, k_{\mathrm{rp}}, \Theta_m^{\mathrm{rp}}$ and nonlinear coefficients. Original $r(t)$ remains perceptual error, while $r_{\mathrm{amp}}$ denotes local-model amplitude. Temperature $\tau_c$ differs from relaxation constant $\tau_l$. Selection threshold $\Theta$ differs from reactivation threshold $\Theta_m^{\mathrm{rp}}$ and programme-value threshold $\theta_Q$. These extensions preserve the definitions of MEM's basic quantities.

## B1 State and structure of MEM

| Symbol | Unambiguous meaning and range |
| --- | --- |
| $t$, $\Delta t$, $k$ | Time, positive time step and integer step index, with $t = k\Delta t$. In dimensionless examples, the time unit is conventional. |
| $x(t)$, $y(t)$ | Vectors of external readings and interoceptive/proprioceptive readings, respectively, with dimensions $d_x, d_y$. They do not constitute the entire state. |
| $n(t)$, $n_r$, $n_r^{\min}$, $n_r^{\max}$, $R$ | Regulated-variable vector, its component and lower and upper tolerance bounds. Symbol $R$ gives the number of regulated resources. Units depend on the resource. |
| $\Delta n_r^-$, $\Delta n_r^+$, $d(t)$ | Nonnegative one-sided violations and the vector of all $2R$ violations, distinguished from forcing $d_{\mathrm{in}}$. |
| $b(t)$, $h(t)$, $s(t)$ | Bodily, motivational and memory context, representational activity, and programme-selection state $s = (h, b, n)$. |
| $h_i^{(l)}$, $i$, $j$, $k$, $l$, $r$, $q$ | Activity of unit $i$ at level $l$. Other letters in sums index sources or components. Summation index $k$ is not a coupling parameter. |
| $f_i^{(l)}$, $\theta_i^{(l)}$ | Activation function and additive argument offset. A negative offset can represent a threshold. |
| $A_i^{\mathrm{ff},l}$, $A_i^{\mathrm{lat},l}$, $A_i^{\mathrm{fb},l}$, $A_i^{\mathrm{int},l}$, $A_i^{\mathrm{ctx},l}$ | Feedforward, lateral, feedback, interoceptive and contextual input streams, distinguished from global affect $A(t)$. |
| $W_{ij}^{\mathrm{ff},l}$, $W_{ik}^{\mathrm{lat},l}$, $W_{ij}^{\mathrm{fb},l}$, $W_{ir}^{\mathrm{int},l}$, $W_{iq}^{\mathrm{ctx},l}$ | Weights from the second index to the first in the respective streams. Dimensions follow from source and receiving unit counts. |
| $A^{\mathrm{tot},l}$, $A^*$, $W^{\mathrm{eff}}$ | Total activation argument, its value at the operating point and the matrix of effective influences for the subsystem under investigation. |

| Symbol | Unambiguous meaning and range |
| --- | --- |
| $h_{\text{sens}}^{\text{ff}}$, $\hat{h}_{\text{sens}}$, $h_{\text{sens}}^{\text{eff}}$ | Feedforward map, memory-reconstructed map and their fusion in the same feature space. A hat denotes reconstruction or prediction, rather than a new receptor. |
| $\lambda$, $\lambda_L$ | Reconstruction share in fusion, from 0 to 1, and separate associative priming gain. |
| $S_m$, $\mu_m$, $\rho_m$, $v_m$ | Semblion indexed by $m$, its prototype, context and valence. Prototype dimension matches its map, context has the dimension of $b$ and valence is a bounded scalar. |
| $L_{mn}$, $L_{\max}$, $B_m$ | Association strength from semblion $n$ to $m$, maximum weight and incoming-weight-sum budget. |
| $u_m$, $q_m$, $\tilde{u}_m$, $a_m$ | Raw matching score, associative priming, post-priming score and normalised activation share. Here $a_m \in [0,1]$, distinct from action $a(t)$. |
| $\text{sim}$, $\alpha_s$, $\beta_b$, $\xi_v$ | A chosen explicit similarity function and weights of the sensory, contextual and valence components of matching. |
| $\mathcal{M}_{\text{form}}$, $\mathcal{M}_{\text{content}}$, $g$ | Index sets of form and content representations and local competition-pool index. Pool index $g$ is distinct from affect function $g(\cdot)$. |
| $C_g(t)$, $W_g(t)$, $W(t)$, $\tau_c$, $\Theta$ | Pool candidate set, pool winners, combined winners, positive competition temperature and activation-share threshold in the MEM core. |
| $\mathbf{L}_m, \mathcal{N}_m, \mathcal{D}_{L,m}, \ell$ | Association row, source set for representation m, closed convex admissible-row set and its element. Projection is Euclidean. |
| $U_F, U_C, x_F, x_C, \hat{h}_F, \hat{h}_C$ | Matrices of four form and content prototypes with 12 features, and cues and reconstructions in the experimental modalities. |
| $\lambda_{\text{rec}}, s_g, L_{FC}, L_{CF}$ | Reconstructed-component gain, fused map for modality g and interpool association matrices, directed from the second index to the first. |

## B2 Learning regulation and language

| Symbol | Unambiguous meaning and range |
| --- | --- |
| $\Omega$, $\mathcal{D}_\Omega$ | All plastic memory parameters and their admissible set. |
| $\text{Proj}_{\mathcal{D}}$, $\text{clip}$, $[z]_+$ | Projection onto the specified set, clipping to an interval and positive part $\max(0, z)$. The set or interval is specified with each rule. |
| $\eta_\mu$, $\eta_\rho$, $\eta_L$, $\eta_W$, $\eta$, $\eta_0$ | Learning steps for prototypes, contexts, associations and network weights, together with overall plasticity rate and its baseline. Discrete rules use per-update step sizes. |
| $\chi_m$, $\chi_{mn}$, $e_{mn}$, $\lambda_e$, $\delta_{mn}$, $\gamma_L$ | Quality gates from 0 to 1, coactivation trace, trace-retention coefficient from 0 to 1, nonnegative delay in multiples of $\Delta t$ and association decay per step. |
| $\mathcal{D}_\mu$, $\mathcal{D}_\rho$, $\mathcal{D}_W$ | Compact sets of admissible prototypes, contexts and weights. Projection ensures boundedness. |
| $E$, $E_x$, $E_y$, $\lambda_y$, $\lambda_h$, $\hat{x}$, $\hat{y}$ | Learning error, reading-prediction errors, bodily-error and sparsity weights, and predicted next-state readings. |

| Symbol | Unambiguous meaning and range |
| --- | --- |
| $C(t)$, $\alpha_r$, $\beta_r$ | Nonnegative instantaneous violation cost and its nonnegative weights. Weight units provide a common cost unit. Symbol $C$ as a readout matrix always occurs in a linear-channel expression. |
| $A(t)$, $g(\cdot)$, $m_A$, $m_{\max}$, $\kappa$ | Affect, violation-to-affect function, bounded learning-rate multiplier, its upper bound and the original plasticity-modulation coefficient. |
| $\Pi$, $T_j$, $\mathcal{P}(t)$, $\pi$, $a(t)$ | Programme as a composition of transition operators, elementary operator, programme repertoire, policy distribution over programmes and executed action. |
| $J(\Pi\vert s)$, $Q(\Pi\vert s)$, $\gamma$, $T$ | Predicted cost, value equal to negative cost, discount from 0 to 1 and planning-horizon step count. Higher $Q$ and lower $J$ are preferable. |
| $K(t)$, $\theta_Q$ | Procedural-gap indicator ranging from 0 to 1 and value-adequacy threshold. The indicator is binary and is distinct from the reentry coupling matrix. |
| $I(t)$, $\varepsilon_t$, $\varepsilon_{\min}$, $\varepsilon_{\max}$ | Curiosity, exploration probability and its bounds, all between 0 and 1. Where used, argument-free $I$ in a matrix equation denotes the identity matrix. |
| $h_{\text{evt}}$, $h_{\text{role},j}$, $e_j$, $J_r$, $\otimes$ | Ordered event state, filler of role $j$, orthonormal role-basis vector, role count and tensor product. Symbol $e_j$ differs from trace $e_{mn}$. |
| $z(t)$, $\lambda_z$, $U_z$, $h_{\text{form}}$ | Sequence trace, its retention from 0 to 1, activation-input matrix and form subvector. Symbol $z(t)$ is a temporal state, while argument-free $z$ in a resolvent is complex frequency. |
| $\zeta(t)$, $F_{\text{env}}$, $R_A$, $R_B$ | Environmental state, its transition rule and agent receptor mappings. Symbol $\zeta(t)$ differs from an individual operator eigenvalue $\zeta$. |
| $\Xi$, $\Xi_d$, $\xi_t$, $F_{\Delta t}$, $F$ | Extended state, its dynamic component under frozen memory, random forcing, discrete map and continuous vector field. |
| $\alpha_b$, $B_y$, $B_n$, $B_h$ | Context-update coefficient from 0 to 1 and matrices introducing readings, regulation and activity into context. |
| $r(t), \varphi$ | Perceptual error, the squared norm of the feedforward-minus-reconstructed map, and the function combining this error with affect intensity into curiosity. These differ from local-example amplitudes. |
| $d_h, \mathcal{V}, L_{\text{seq}}, \mathcal{L}_{\text{test}}$ | Role-content dimension, finite vocabulary, maximum sequence length and restricted test language. |
| $\psi, \mathsf{U}, \mathsf{S}, \mathsf{D}_+$ | Model of predicted programme consequences, block prototype matrix, softmax competition derivative and positive-part derivative at the operating point. |

## B3 Operators thresholds and persistent states

| Symbol | Unambiguous meaning and range |
| --- | --- |
| $G$, $H$, $D$, $\tau_l$ | Discrete-map Jacobian, continuous-field Jacobian, differentiation operator in expressions such as $DF$ and positive level-relaxation time. Symbol $G$ is dimensionless, while $H$ has inverse-time units. |

| Symbol | Unambiguous meaning and range |
| --- | --- |
| $B$, $C$, $C_o$, $o$ | Perturbation-input matrix, channel-readout matrix, observability-readout matrix and measured output. Dimensions follow from input and output counts. |
| $S(\omega)$, $i$, $\delta u$ | Hermitian cross-spectral matrix, imaginary unit satisfying $i^2 = -1$ and small input perturbation in linearisation. Unit index $i$ in network equations has a separate index range. |
| $R(z; H)$, $z$, $\omega$, $G_{\text{out,in}}$ | Resolvent, complex argument, real angular frequency and selected-channel transfer function. For a harmonic response, $z = i\omega$. |
| $H^{\dagger}$, $H^{\top}$, $\Vert\cdot\Vert_2$, $\Vert\cdot\Vert_F$ | Hermitian adjoint, transpose, Euclidean or induced spectral norm, and Frobenius norm. |
| $\nu(H)$, $\varepsilon_0$, $\Lambda_{\varepsilon}(H)$, $\sigma(H)$, $\varepsilon$ | Normalised commutator measure, positive regulariser with units $H^2$, pseudospectrum, spectrum and operator-perturbation size in the pseudospectrum definition. Here $\varepsilon$ has units $H$, distinct from exploration probability. |
| $G_{\text{max}}$, $\omega_H$, $\alpha_{\text{sp}}$ | Maximum propagator amplification, numerical abscissa of the Hermitian part and spectral abscissa. The first is dimensionless and the other two have inverse-time units. |
| $v$, $v_0$, $v_s$, $v_e$, $v_c$ | Small state deviation, initial condition and its sensory, executive and associative components, with fixed coordinate scaling. |
| $H_{ij}$, $N_i$, $H_{\text{rec}}$, $H_{\text{ref}}$ | Derivative block of group $j$ influence on $i$, group dimension, full representational operator and reduced executive operator. |
| $H_{\text{base}}$, $K_{\text{rp}}$, $k_{\text{rp}}$ | Baseline component, selected reconstruction-pathway matrix and its dimensionless multiplier. The first two have inverse-time units. |
| $R_{ss}$, $R_{cc}$, $\mathcal{L}_{\text{rp}}$ | Open-subsystem resolvents and dimensionless matrix for one feedback traversal. |
| $d_{\text{in}}$, $B_{\text{in}}$, $c_m$, $o_m$ | Experimental forcing, its input matrix, pattern-readout vector and scalar response. Here $\Vert c_m \Vert_2 = 1$ in scaled coordinates. |
| $\mathcal{A}_m(H, v_0)$, $T_{\text{rp}}$, $\Theta_m^{\text{rp}}$ | Maximum channel readout, test window and reactivation threshold. Amplitude and threshold have identical units. |
| $k_{\text{lin}}$, $k_{\text{eff},m}$ | First linear-stability-loss threshold and task-specific channel-reactivation threshold. Both may be infinite. |
| $c_{\lambda}$, $d_{\lambda}$, $\mathbf{w}_{\lambda}$, $k_0$, $d_k$, $d_{\Theta}$, $\Theta_{m,0}^{\text{rp}}$ | Parameters of functions modulating fusion, gain and threshold through affect. Exponents and logistic arguments are dimensionless. |
| $\kappa_{\text{sat}}$, $\beta_3$, $\kappa_5$ | Coefficients of purely inhibitory cubic saturation, positive cubic feedback and quintic inhibition. For amplitude unit $u$, their units are $1/(\text{time}\,u^2)$, $1/(\text{time}\,u^2)$ and $1/(\text{time}\,u^4)$, respectively. |
| $r_{\text{amp}}$, $e_+$, $a_k$, $r_{\text{amp},-}$, $r_{\text{amp},+}$ | Amplitude on the dominant line, its unit vector, positive linear-decay rate, unstable threshold and stable nonzero amplitude. |
| $\mathcal{A}_m^{\text{att}}$, $\mathcal{B}$, $\text{dist}$, $t_*$ | Attractor, its basin, distance and entry time or peak time in the locally specified example. |

| Symbol | Unambiguous meaning and range |
| --- | --- |
| $H_{\mathrm{tr}}$, $k_{\mathrm{tr}}$, $H_{\mathrm{sym}}$, $k_{\mathrm{sym}}$, $\gamma_{\mathrm{d}}$, $\zeta_{\pm}$ | Triangular operator, its coupling, symmetric operator, its coupling, damping and eigenvalues of that operator. These local-example parameters differ from discount and fusion. |
| $H_{\mathrm{nn}}$, $H_{\mathrm{n}}$ | Nonnormal and normal operators in the numerical example with shared spectrum. |
| $H_1$, $H_2$, $C_{12}$, $C_{21}$, $H_{\mathrm{multi}}$, $\Delta_{12}$ | Two modality operators, their couplings, coupled operator and output-interaction contrast. |
| $P$, $M$, $\Vert v \Vert_M$ | Invertible coordinate-change matrix, positive-definite metric and its norm. Symbol $P$ differs from repertoire $\mathcal{P}$ and partner model $P_\psi$. |
| $H_{uu}$, $H_{ll}$, $H_{ul}$, $H_{lu}$, $h_u$, $h_l$, $u$ | Higher- and lower-level blocks and activities in Appendix A. Symbol $u$ is forcing introduced through matrix $B_u$. |
| $\tau_0, t_{\mathrm{max,phys}}$ | Positive physical unit of model time, equal to the decay constant in Appendix A, and physical time of maximum amplification. |
| $\theta_{\mathcal{B}}(H, q), q, a, \mathcal{A}_{+}^{\mathrm{att}}$ | Amplitude threshold in unit direction q, the direction itself, positive cue amplitude and positive active attractor. This is not a spherical threshold for all states. |
| $\tilde{v} = Pv, \odot j$ | Local coordinates after a basis change and elementwise power j. The metric is transformed together with the nonlinearity. |

## B4 Development and communication

| Symbol | Unambiguous meaning and range |
| --- | --- |
| $\mathcal{K}_k$, $\mathcal{T}$, $k$ | Convention distribution in a cultural generation, transmission rule and local generation index. They differ from procedural gap $K(t)$ and transition operator $T_j$. |
| $\Phi_\Omega$, $e$, $E$ | Composition of specified learning rules, their trace set and available errors. Memory updates include previously defined prototypes and weights. |
| $s^A$, $s^B$, $\Omega^A$, $\Omega^B$, $o^B$, $\hat{o}^{B\mid A}$ | Agent states and memories, receptor-accessible response of $B$ and its prediction by $A$. |
| $P_{\psi^A}$, $\psi^A$, $E_{\mathrm{soc}}^A$, $\eta_{\mathrm{soc}}$, $\mathcal{D}_\psi$ | Partner-response model, its parameters, error, learning step and parameter constraint. |
| $H_A$, $H_B$, $C_{AB}$, $C_{BA}$, $H_{\mathrm{dyad}}$ | Subsystem operators for both agents, environmentally transmitted couplings and the full dyad operator. |
| $I(C_A; U \mid Z)$, $C_A$, $U$, $Z$, $p(c, u, z)$ | Conditional mutual information, content available to the sender, message, shared context and their joint distribution. Symbols $c, u, z$ denote values of these variables. Conditional distributions derive from the same joint distribution. Natural logarithms express information in nats. Zero-probability contributions are zero. |

In derivatives, $\delta_{ij}$ and $\delta_{lk}$ denote Kronecker deltas, equal to one for matching indices and zero otherwise. They differ from delays $\delta_{mn}$. Notation $\mathbb{E}$ denotes expectation over an explicitly assumed trajectory distribution, and $\mathrm{Re}$ the real part. Expression $O(\Vert v \Vert^2)$ denotes a remainder of at least second order. Retention parameters, projections and nonlinearities require values in a specific implementation. This list defines their roles and domains without prescribing empirical data.

**Link to the MEM reproducibility package: https://www.dropbox.com/scl/fi/w2inz56if2bs9v71nwrhj/MEM_Reproducibility_Package.zip?rlkey=lxmctwxob766b4zu7y75l2mst&st=j3wf8mlb&dl=0**